\documentclass[]{aastex7}

\usepackage{amssymb}
\usepackage{amsmath}
\usepackage{gensymb}
\usepackage{graphicx}
\usepackage{xcolor}
\usepackage{natbib}

\newcommand{\hi}{H{\sc i}}

\newcommand{\mh}{M_{{\rm H}{\textsc i}}}
\newcommand{\lh}{\rm L_{H{\textsc i}}}

\newcommand{\mstar}{\rm M_*}

\newcommand{\mb}{\rm M_B}
\newcommand{\hii}{H{\sc i} 21\,cm}
\newcommand{\msun}{\rm M_{\odot}}
\newcommand{\msunyr}{\rm M_{\odot}\:yr^{-1}}
\newcommand{\kms}{km~s$^{-1}$}

\shorttitle{The GMRT H{\sc i} 21cm survey of the EGS}
\shortauthors{A. Bera et al.}
\graphicspath{{./}{figures/}}

\begin{document}

\title{The Giant Metrewave Radio Telescope H{\sc i} 21\,cm survey of the Extended Groth Strip}

\author[0000-0000-0000-0000,sname=Bera,gname=Apurba]{Apurba Bera}
\affiliation{National Centre for Radio Astrophysics, Tata Institute of Fundamental Research, Pune 411007, India}
\affiliation{International Centre for Radio Astronomy Research, Curtin University, Bentley, WA 6102, Australia}
\affiliation{ASTRON, the Netherlands Institute for Radio Astronomy, Oude Hoogeveensedijk 4, 7991 PD, Dwingeloo, The Netherlands}
\affiliation{Inter-University Centre for Astronomy and Astrophysics, Pune 411007, India}
\email{bera@astron.nl}

\author[0000-0000-0000-0000,sname=Kanekar,gname=Nissim]{Nissim Kanekar}
\affiliation{National Centre for Radio Astrophysics, Tata Institute of Fundamental Research, Pune 411007, India}
\email{nkanekar@ncra.tifr.res.in}

\author[0000-0000-0000-0000,sname=Chengalur,gname=Jayaram]{Jayaram N. Chengalur}
\affiliation{National Centre for Radio Astrophysics, Tata Institute of Fundamental Research, Pune 411007, India}
\email{chengalur@ncra.tifr.res.in}

\author[0000-0000-0000-0000,sname=Bagla,gname=Jasjeet]{Jasjeet S. Bagla}
\affiliation{Indian Institute of Science Education and Research Mohali, Knowledge City, Sector 81, Sahibzada Ajit Singh Nagar, Punjab 140306, India}
\email{jasjeet@iisermohali.ac.in}


\begin{abstract}
We report a 347-hr upgraded Giant Metrewave Radio Telescope (GMRT) survey of the Extended Groth Strip (EGS), covering the frequency range $\approx970-1370$~MHz in a single pointing centred at $RA=14^h20^m00^s$, $Decn.=52^{\circ}54'00''$, and aimed at measuring the atomic hydrogen (H{\sc{i}}) properties of galaxies at $z\lesssim0.4$. Our  GMRT 1.2~GHz continuum image has an RMS noise of $\approx2.0\mu$Jy~Beam$^{-1}$ at an angular resolution of $\approx2\farcs5\times2\farcs3$, the deepest current radio image of the EGS. The  GMRT spectral cubes have an RMS noise of $\approx55\mu$Jy~Beam$^{-1}$ per 97.5~kHz channel at $\approx 1.1$~GHz, and  a $5\sigma$ H{\sc{i}} mass sensitivity of $\approx9.3\times10^{10}\,M_\odot$ at $z=0.4$ at a spatial resolution of $50$~kpc. We stacked the H{\sc{i}}~21\,cm cubes of 441 blue star-forming galaxies at $0.2\leq z\leq0.42$, with accurate spectroscopic redshifts from the DEEP2/DEEP3 catalogues, to obtain an $\approx8\sigma$ detection of the stacked H{\sc{i}}~21\,cm emission signal, with an average H{\sc{i}}~21\,cm line luminosity of $L_{\rm{H}\textsc{i}}=(9.3\pm1.2)\times10^4$~Jy~Mpc$^2$~km~s$^{-1}$, implying a mean H{\sc{i}} mass of $M_{\rm{H}\textsc{i}}=(1.72\pm0.28)\times10^9\;M_\odot$. We measure a median H{\sc{i}}-to-stellar mass ratio of $\approx(2.7\pm0.5$), and a median H{\sc{i}} depletion timescale of $\approx(3.5\pm0.7)$~Gyr, for blue star-forming galaxies with a median stellar mass of $\langle{M_*}\rangle=4.5\times10^8\;M_\odot$ and a median SFR of $\approx0.35\;M_\odot$~yr$^{-1}$. 
We find that the $M_{\rm{H}{\textsc i}}-M_*$ relation of the GMRT-EGS survey is in reasonable agreement with that from the VLA-CHILES and MIGHTEE-HI surveys, suggesting that the \hi\ properties of star-forming galaxies do not evolve significantly over the last 4~Gyr.

\end{abstract}


\section{Introduction} 
\label{sec:intro}

Neutral atomic hydrogen (\hi) is the main constituent of the interstellar medium (ISM) of typical star-forming galaxies and acts as the gas reservoir for star-formation activity. While \hi\ influences the star-formation process only indirectly --- molecular gas is the immediate fuel for star-formation --- the paucity of \hi\ in quiescent galaxies in the local Universe \citep[e.g.][]{serra12,catinella18mnras,maccagni17wsrt,dingo23,li25} indicates that exhaustion of the \hi\ reservoir leads to suppression and eventual quenching of star formation in galaxies \citep[e.g.][]{saintonge22}. To understand how the changes in the \hi\ reservoir in galaxies influence their evolution through cosmic time, it is necessary to determine the redshift evolution of the \hi\ properties of galaxies, and connect the \hi\ properties to the stellar properties and star-formation activity. 

The spin-flip \hii\ line is the sole known direct tracer of the \hi\ content of galaxies. For optically-thin \hii\ emission \citep[which is expected to be approximately the case in most galaxies; although see][]{braun09,braun12}, the total \hi\ mass within the telescope beam is proportional to the integrated \hii\ line luminosity. In addition, the \hii\ line is an excellent tracer of the large-scale kinematics of galaxies, with interferometric \hii\ mapping studies of galaxies yielding information on both the structure of dark matter halos \citep[e.g.][]{casertano91,begum08mnras} and connections between the galaxy rotational velocity and the baryonic and dark matter masses \citep[e.g.][]{tully77,mcgaugh00,lelli19}. Unfortunately, the low Einstein A-coefficient of the \hii\ line implies that it is very difficult to even detect, let alone image, \hii\ emission from individual galaxies at even relatively low redshifts, $z \gtrsim 0.1$ with the best radio telescopes today. Measuring the \hi\ content and kinematics of high-redshift galaxies has hence been the primary driver for the construction of next-generation radio telescopes like the Square Kilometre Array \citep[e.g.][]{carilli04}.

The above weakness of the \hii\ line has meant that two survey strategies have been followed in order to make progress in measuring the \hi\ properties of high-$z$ galaxies. The first of these has involved deep integrations targetting specific galaxies, galaxy clusters, or deep fields, aiming to detect \hii\ emission from individual galaxies.  For example, the BUDHIES survey \citep[e.g.][]{verheijen07,jaffe12apj,jaffe13mnras} used $\approx 2300$~hours of time on the Westerbork Synthesis Radio Telescope to measure \hii~emission from about 160 galaxies in two galaxy clusters at $z\approx0.2$. The HIGHz survey with the Arecibo Telescope measured the \hi\ content of 39 massive star-forming galaxies at redshifts $0.17 \lesssim z \lesssim 0.25$ \citep{catinella15mnras}. The VLA-CHILES survey is currently using a 1000-hour integration on the COSMOS field with the Karl G. Jansky Very Large Array (VLA), to detect and map \hii\ emission from individual galaxies out to $z \approx 0.47$ \citep[e.g.][]{fernandez16apj, bluebird26}. The MIGHTEE-HI survey with the MeerKAT telescope has recently detected \hii\ emission from $\approx 11$ galaxies out to $z \approx 0.38$ \citep{jarvis25}, while six galaxies at $z \approx 0.4$ were detected in \hii\ emission by the FAST Ultra-Deep Survey \citep{xi24}. Finally, the $\approx 3300$~hour LADUMA survey, now under way with the MeerKAT telescope, aims to detect \hii\ emission from individual galaxies out to $z \approx 1.4$ \citep[e.g.][]{blyth16random}.

The second survey strategy is based on the use of \hii\ ``stacking'' to measure the average \hii\ properties of a galaxy population at a given redshift \citep[e.g.][]{zwaan00thesis,chengalur01aa,lah07mnras,kanekar16apjl,rhee18mnras}. \hii\ stacking requires a large sample of galaxies with accurately measured spectroscopic redshifts, usually from optical or near-infrared spectroscopy, and hence typically focusses on standard deep fields such as COSMOS, the Chandra Deep Field South, the DEEP2 Galaxy Redshift Survey fields, etc. Recent studies with the upgraded Giant Metrewave Radio Telescope (GMRT), VLA, and MeerKAT have all yielded detections of the stacked \hii\ signal from galaxies at moderate redshifts, $z \lesssim 0.4$ \citep[e.g.][]{bera19apjl,chiles25evolution,bianchetti25,bianchetti25b}. At higher redshifts, GMRT observations of the DEEP2 survey fields and, very recently, the COSMOS field, have yielded the first measurements of the average \hi\ mass of star-forming galaxies during the era of cosmic noon, $z \approx 1-3$ \citep{chowdhury20nature,chowdhury21apjl,chowdhury22apj,kaur26apjl}. These GMRT studies have shown that atomic gas dominates the baryonic mass of galaxies at this epoch \citep{chowdhury22baryon} and that a low gas accretion rate is likely to have caused the drop in star-formation activity in the Universe after the epoch of cosmic noon \citep{chowdhury22apjl,chowdhury23acc}. Further, they have yielded the first estimates of the \hi\ scaling relations and the \hi\ mass function of star-forming galaxies during cosmic noon \citep{chowdhury22scaling,chowdhury24apjl}.

The results of the \hii\ stacking at $z \gtrsim 1$ \citep[e.g.][]{chowdhury20nature,chowdhury23acc} indicate that significant evolution has taken place in the \hi\ properties of galaxies during the last 8~Gyr, i.e. over the redshift interval $z \approx 0-1$.  
The high-sensitivity Band-5 (1000--1450~MHz) receivers of the GMRT, coupled with the new 400-MHz bandwidth correlator \citep{gupta17gmrt}, provides the opportunity to study the evolution of the \hi\ properties of galaxies during this epoch. We have hence carried out a deep GMRT Band-5 survey of the Extended Groth Strip (EGS), with the primary goal of probing the \hi\ properties of galaxies out to $z \lesssim 0.42$. A number of the \hii\ stacking results from the GMRT EGS survey, including the first detection of the stacked \hii\ signal at $z \approx 0.35$, measurement of the \hi\ mass function, estimates of the gas accretion rate and the \hi\ scaling relations, etc have been presented in earlier papers \citep[e.g.][]{bera19apjl,bera22himf,bera23acc,bera23scaling}. Here, we present the full GMRT EGS survey, including the observations, the data analysis, the continuum and spectral line imaging, and the basic results from the \hii\ and continuum stacking analysis. Searches for \hii\ emission from individual galaxies will be presented in a later work.  

We assume a flat $\Lambda$-Cold Dark Matter ``737'' cosmology in this paper, where the cosmological parameters are $H_0 = 70\:{\rm km\:s^{-1}\:Mpc^{-1}}$, $\Omega_m=0.3$, and $\Omega_{\Lambda}=0.7$. All magnitudes quoted in this paper are in the AB system.

\section{The Target Field: the Extended Groth Strip}
\label{sec:field}

\begin{figure}
\begin{center}
\includegraphics[width=0.7\linewidth]{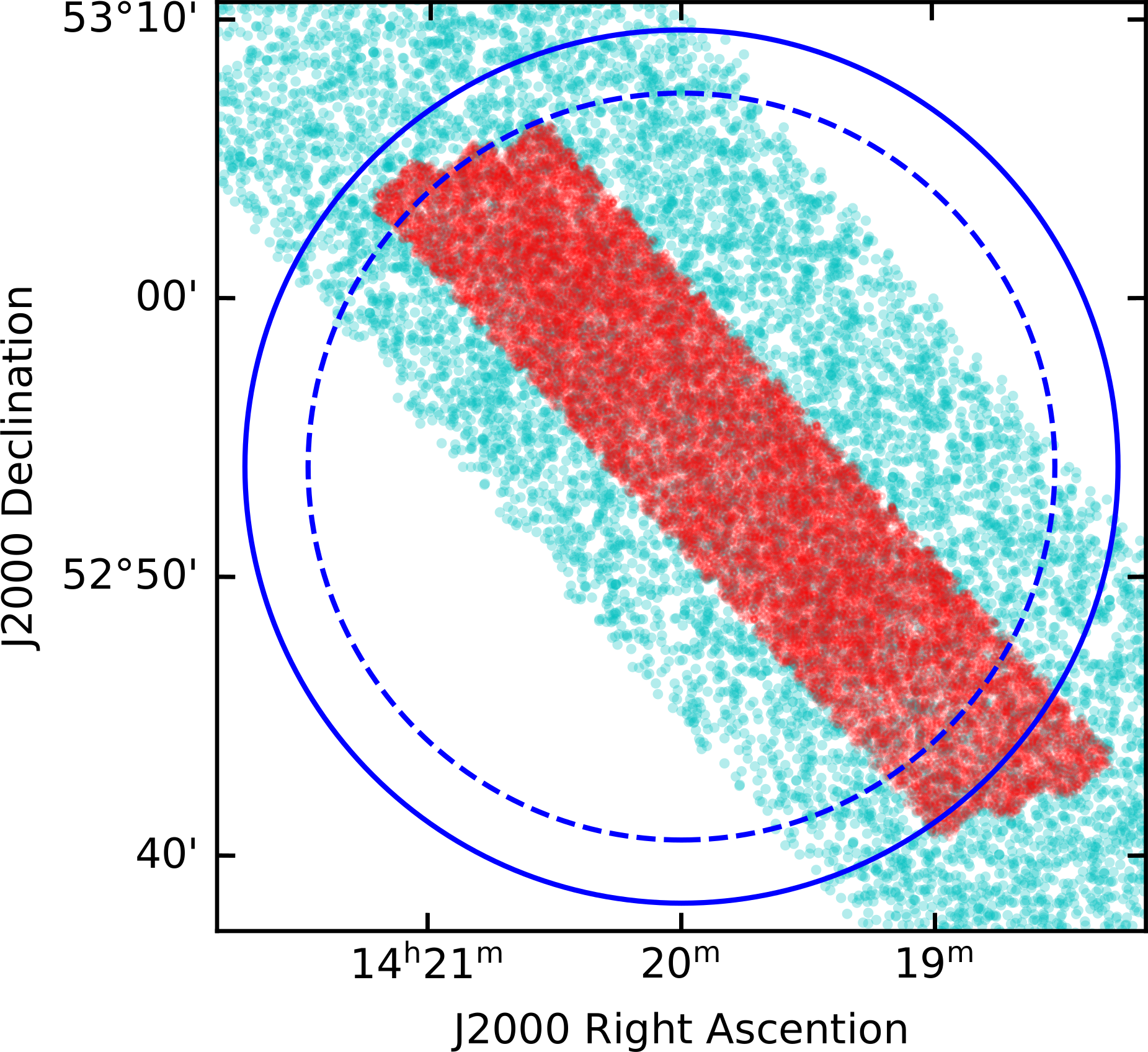}
\caption{Galaxies with spectroscopic redshifts in the range $0 \leq z \leq 0.42$ in the EGS: The small cyan circles indicate galaxies from the DEEP2 and the DEEP3 redshift surveys \citep{newman13apjs,cooper11apjs}. The sky coverage of the CANDELS survey \citep[e.g.][]{koekemoer11apj} is shown in red. The solid and the dashed blue circles show, respectively, the FWHMs of the GMRT primary beam at 1.0~GHz and 1.2 GHz, around the pointing centre  of the GMRT observations.
}
\label{fig:egs}
\end{center}
\end{figure}

One of the main science goals of our planned survey is the measurement of the average \hi\ properties of star-forming galaxies out to $z \approx 0.4$, via an \hii\ stacking analysis. This critically requires a large sample of galaxies with known sky positions and accurate spectroscopic redshifts out to $z \approx 0.4$, so as to align the \hii\ emission signals from the different galaxies in velocity. To avoid smearing of the stacked \hii\ signal in velocity space, the uncertainty in galaxy redshifts $\Delta z$ must be significantly smaller than the typical width of their \hii\ emission lines ($\approx 300$~\kms), i.e. $\Delta z \ll 0.0014$ for $z \approx 0.4$. Of course, the galaxies must all lie within the interferometer field of view and redshift coverage, so that their \hii\ emission signals can be observed simultaneously. The requirement of a large number of galaxies with accurate spectroscopic redshifts at $z \approx 0.4$ over a sky area that is fairly well matched to the GMRT Band-5 primary beam (see below) picks out the EGS for our survey. 

The EGS is a field centred at ${\rm RA}~\approx {\rm 14h19m}, {\rm declination} \approx +52^{\circ}$50', offering a large up-time ($\approx 11$ hours) and excellent UV coverage for the GMRT. This field has outstanding multi-wavelength coverage, including Hubble Space Telescope ACS and WFC3 optical and near-infrared imaging \citep[e.g.][]{davis07,lotz08,koekemoer11apj}, Spitzer MIPS and IRAC mid-infrared imaging \citep[e.g.][]{dickinson07,barmby08}, Chandra X-ray imaging \citep[e.g.][]{laird09}, and deep GALEX near- and far-ultraviolet imaging \citep[see Table~4 of][for a detailed list]{newman13apjs}. Most importantly, it has outstanding spectroscopic redshift measurements from the DEEP2 and DEEP3 surveys with the DEIMOS spectrograph on the Keck-II telescope \citep{davis03,weiner05}, for all galaxies with R-band magnitude $R\leq24.1$ \citep{vogt05,cooper11apjs,newman13apjs}. The redshift coverage of the DEEP2 and DEEP3 surveys for the EGS ($0<z<1.4$) includes the target redshift range of our GMRT survey, while the redshift accuracy of $\lesssim 60$~\kms\ is amongst the best for wide-area spectroscopic surveys, and {more than adequate to align the \hii\ emission line of typical star-forming galaxies}. In passing, we note that the FWHM of the GMRT Band-5 primary beam at $\approx 1$~GHz is $\approx 30'$. This is smaller than the length ($\approx 2^\circ$) but larger than the width ($\approx 16'$) of the region with DEEP2/DEEP3  spectroscopy in the EGS, implying that the region with DEEP2/DEEP3 coverage does not fill the GMRT primary beam at 1~GHz (see Figure~\ref{fig:egs}). {While spectroscopic coverage has recently been obtained for galaxies at these redshifts in the rest of the GMRT primary beam via the DESI survey \citep{desi25}, the number of DESI galaxies in the GMRT field of view in the EGS is still relatively small and with a mixed selection function (see Section~\ref{sec:sample}); we have hence restricted the present analysis to galaxies with DEEP2/DEEP3 spectroscopy.}

The pointing centre for the GMRT \hii\ survey was chosen to be ${\rm RA} ={\rm 14h20m}, {\rm declination} = +52^{\circ}54'$, so as to place the central region of the EGS, which has the richest multi-wavelength data, within the FWHM of the GMRT primary beam. Figure~\ref{fig:egs} shows the sky coverage of the EGS in the DEEP2 and DEEP3 surveys, including all galaxies with spectroscopic redshifts \citep[quality~$=3, 4$\footnote{{The RMS error on the redshifts is $\approx 62$~\kms\ for quality=3 and $\approx 22$~\kms\ for quality=4 \citep{newman13apjs}.}}; ][]{newman13apjs}  in the redshift range $0 < z < 0.42$. The FWHMs of the GMRT primary beam at 1000~MHz (corresponding to $z \approx 0.42$ for the \hii\ line) and 1200~MHz ($z \approx 0.18$ for the \hii\ line) around the pointing centre are shown as the blue solid and dashed circles, respectively.

\section{The GMRT observations, data analysis, and results}
\label{sec:survey}

\begin{table*}
\centering
\caption{The GMRT observations of the EGS}
\begin{tabular}{c c c c c c}
\hline 
Observing cycle (dates) & Total time & On-source time & Frequency coverage & RMS noise $^*$ & Beam size$^{**}$ \\
& hrs & hrs & MHz & ($\mu$Jy~beam$^{-1}$) & \\
\hline
31 (March--April, 2017)	&	125 & $\approx 77$  & 1000--1400 & 76  & $3.6'' \times 2.8''$ \\
34 (April--May, 2018)	&	50  & $\approx 40$  & 970--1370  & 111 & $3.5'' \times 3.0''$ \\
35 (March, 2019)		&	70  & $\approx 53$  & 970--1370  & 76  & $3.0'' \times 2.7''$ \\
36 (April--June, 2019)	&	102 & $\approx 80$  & 970--1370  & 73  & $3.3'' \times 2.8''$ \\
Total                   &   347 & $\approx 250$ &                & 55$^{\dagger}$  & $3.9'' \times 3.9''$ \\
\hline 
\end{tabular}

$^*$For a 97.5~kHz frequency channel at 1.1~GHz. \\
$^{**}$The FWHMs of the major and minor axes of the synthesized beam in a 97.5~kHz frequency channel at 1.1~GHz. \\
$^{\dagger}$The RMS noise in a 97.5~kHz frequency channel at 1.1~GHz on the final spectral cube constructed by convolving the four cubes from Cycles 31--36 to a common circular beam (whose FWHM at 1.1~GHz is listed in the last column) and averaging with weights proportional to the on-source times. 
\label{tab_observations}
\end{table*}

\subsection{The GMRT Observations}
\label{sec:obs}

The GMRT Band-5 observations of the EGS were carried out over four observing cycles, in proposals 31\_038 (PI: J.~S.~Bagla), 34\_083 (PI: N.~Kanekar), 35\_085 (PI: A.~Bera), and 36\_064 (PI: A.~Bera), between March~2017 and June~2019, with a total observing time of $\approx 347$~hours. The observational details are listed in Table~\ref{tab_observations}. All observing sessions were scheduled in the late evening or night, to minimize local radio frequency interference (RFI) from human activities. Observations of the standard calibrator 3C286 were used to calibrate the flux density scale, while observations of the nearby compact source 1400+621 were used to determine the antenna-based gains and bandpass shapes. The former source was observed at least twice in every observing session, while each 50m run on the EGS was interleaved between 5m runs on 1400+621. The length of individual observing sessions varied between 4 and 11~hours. A bandwidth of 400~MHz was used for all observations, with 8192 channels, to obtain a frequency resolution of 48.8~kHz. The data were recorded with a time resolution of $\approx 8.1$~seconds, to avoid time-smearing on the 25-km GMRT baselines.

In Cycle 31, the frequency range 1000--1400 MHz was used for the observations, with the GMRT Analog Backend local oscillator (LO) set at 1400~MHz. It was found that this choice of LO results in a reduced sensitivity at frequencies $\lesssim 1020$~MHz. To increase the sensitivity for the highest-redshift galaxies ($z\approx 0.42$), we used an LO of 970~MHz in the later cycles (34, 35, and 36), resulting in a frequency coverage of 970--1370~MHz, with good sensitivity at frequencies $\gtrsim 990$~MHz.

\subsection{Data Analysis: Data editing and calibration}
\label{sec:cal}

The initial data editing and calibration were carried out in the ``classic'' {\sc aips} software package \citep[Astronomical Image Processing System\footnote{http://www.aips.nrao.edu};][]{greisen03book}, following standard procedures. For each observing run, after first editing out non-working antennas, the task {\sc fring} was used to measure the fixed delay for each antenna, using a short scan on the flux calibrator. Next, after further editing of bad data on the flux density and phase calibrators, the task {\sc calib} was used to determine the time-dependent antenna-based gains, using a single frequency channel chosen to be relatively free from RFI, and excluding the shorter, central-square baselines which tend to be more affected by RFI. The calibrated visibilities on the flux and phase calibrators were then inspected, and any outliers edited out, before solving for the antenna-based gains again. This process was repeated until no bad data could be identified on the calibrators. 

Next, as mentioned above, the phase calibrator 1400+621 was also used for bandpass calibration; this allowed us to solve for the antenna bandpass shapes approximately every hour, and to thus correct for temporal variation. For each observing epoch, we initially measured the spectral shape of 1400+621, using the scan on this source immediately after the scan on 3C286. The spectrum was found to be well described by a power law, with flux density $S_\nu \propto \nu^{-0.79}$. This was used with the task {\sc bpass} in {\sc aips} to solve for the antenna-based bandpass shapes.

Finally, the antenna-based gains and bandpass shapes measured from the scans on 1400+621 were interpolated onto the EGS scans. The calibrated EGS visibilities were then Hanning-smoothed and resampled, to obtain a calibrated data set at a frequency resolution of $\approx 97.5$~kHz.

\subsubsection{Identification and removal of RFI-affected data}
\label{subsec:flagging}

{To identify and excise RFI, we used a semi-automated software\footnote{{A more detailed description of this software can be found in Chapter~2 of \citet[][\url{http://hdl.handle.net/10603/405069}]{bera22thesis}.}} developed for this survey --- using some of the algorithms from the existing \textsc{flagcal} package \citep{prasad12ea} --- designed specifically to identify and remove data affected by low-level RFI while minimizing over-flagging and unnecessary loss of good data. The software includes sub-routines to identify RFI-affected channels and time-stamps (integrations) for individual baselines, as well as to isolate and exclude severely-affected baselines. Bad data are identified based on outliers of the distribution using the median absolute deviation (MAD) statistic, which is relatively robust against the presence of outliers. The outlier excision thresholds are calculated under the assumption that the data have intrinsic Gaussian statistics, and allow for a user-defined multiplicative tolerance factor. The flagging algorithm works recursively, starting with a very high tolerance factor, and gradually lowering the tolerance factor, to avoid the removal of good data due to biased statistics in the presence of strong outliers. The software was initially applied to the calibrated visibilities at the original frequency resolution, with a high tolerance factor, to remove the worst of the RFI-affected data, before the frequency-averaging and imaging and self-calibration. Following the first round of amplitude-and-phase self-calibration and continuum subtraction (see below), the RFI-excision software was applied to the residual visibilities of the frequency-averaged dataset with a more stringent tolerance factor. Finally, the software was applied to the residual visibilities at the original frequency resolution (after applying the gains from the self-calibration procedure and subtracting out the continuum), again with a low tolerance factor, to excise low-level RFI. This iterative procedure was found to be effective in removing most low-level RFI, while retaining good data. }

\subsubsection{Self-calibration of visibilities}
\label{subsec:selfcal}

{After the initial RFI excision, the visibilities were} averaged in frequency to a channel width of $\approx 781$~kHz, to reduce the data volume while not producing significant bandwidth smearing. This averaged visibility data set was used for continuum imaging and self-calibration. The self-calibration was also done in {\sc aips}, to use {\it robust} calibration. However, since the multi-frequency synthesis algorithm \citep{rau11aa} had not been implemented in {\sc aips}, we used standard bandwidth synthesis, applicable when the fractional bandwidth is $\lesssim 12$\%. For this, we split the data into four partially overlapping sub-bands, each of 120~MHz bandwidth, and carried out imaging and self-calibration of each 120-MHz sub-band in {\sc aips} independently. The frequency overlap ensured that the \hii\ emission from any individual galaxy does not fall at the boundary of two sub-bands.

The visibility data of each sub-band were imaged using the task {\sc imagr}, with robust weighting \citep{briggs95}, using a {\sc robust} value of $-1$. 3-D imaging was used, with multiple facets covering a large region out to the first null of the GMRT primary beam at 1200~MHz, and additional fly's-eye facets covering known radio sources with L-band flux densities $\geq 50$~mJy within a radius of $1^\circ$ of the pointing centre. The continuum image was then used to self-calibrate the visibility data, solving for the phases of the antenna-based gains, using a solution interval of 2~min. These gains were then applied to the visibilities, and the calibrated data again imaged using {\sc imagr}. An iterative imaging and self-calibration procedure was followed, with a few rounds of phase-only self-calibration, until no improvement was seen in either the gains or the image on further self-calibration. A single round of amplitude-and-phase self-calibration was then carried out, again with a solution interval of 2~min, and the gains applied to the visibilities. The model visibilities (up to the first negative in each facet) were then subtracted from the calibrated visibilities using the task {\sc uvsub}. The residual data were then inspected for RFI and other systematic effects using the above automated RFI-filtering software, and bad data were edited out. The edited visibilities were again self-calibrated, in amplitude and phase, to determine the antenna-based gains, and the imaging, self-calibation, continuum-subtraction and data editing procedure repeated until the gains and the image showed no improvement on further imaging and self-calibration. The phase-only self-calibration and imaging procedure typically required $3-5$ iterations to converge, while the amplitude-and-phase self-calibration and imaging (and flagging) procedure typically converged in $2-3$ iterations. In passing, we note that visibilities between the GMRT central square baselines were again not used for the continuum imaging or self-calibation, due to the possibility that they could be affected by RFI. 

The above imaging and self-calibration procedure was applied to the visibilities of the first GMRT observing cycle, 31. For data from the later cycles, the continuum image from Cycle~31 was used as the initial model for self-calibration. Finally, for each sub-band, the data from all four observing cycles were concatenated, and a joint self-calibration and imaging procedure was run to obtain the final antenna-based gains. These were then applied to the original calibrated high-resolution visibility data set.

\subsection{Continuum Imaging}
\label{sec:cont}

\begin{figure}
\begin{center}
\includegraphics[width=\linewidth]{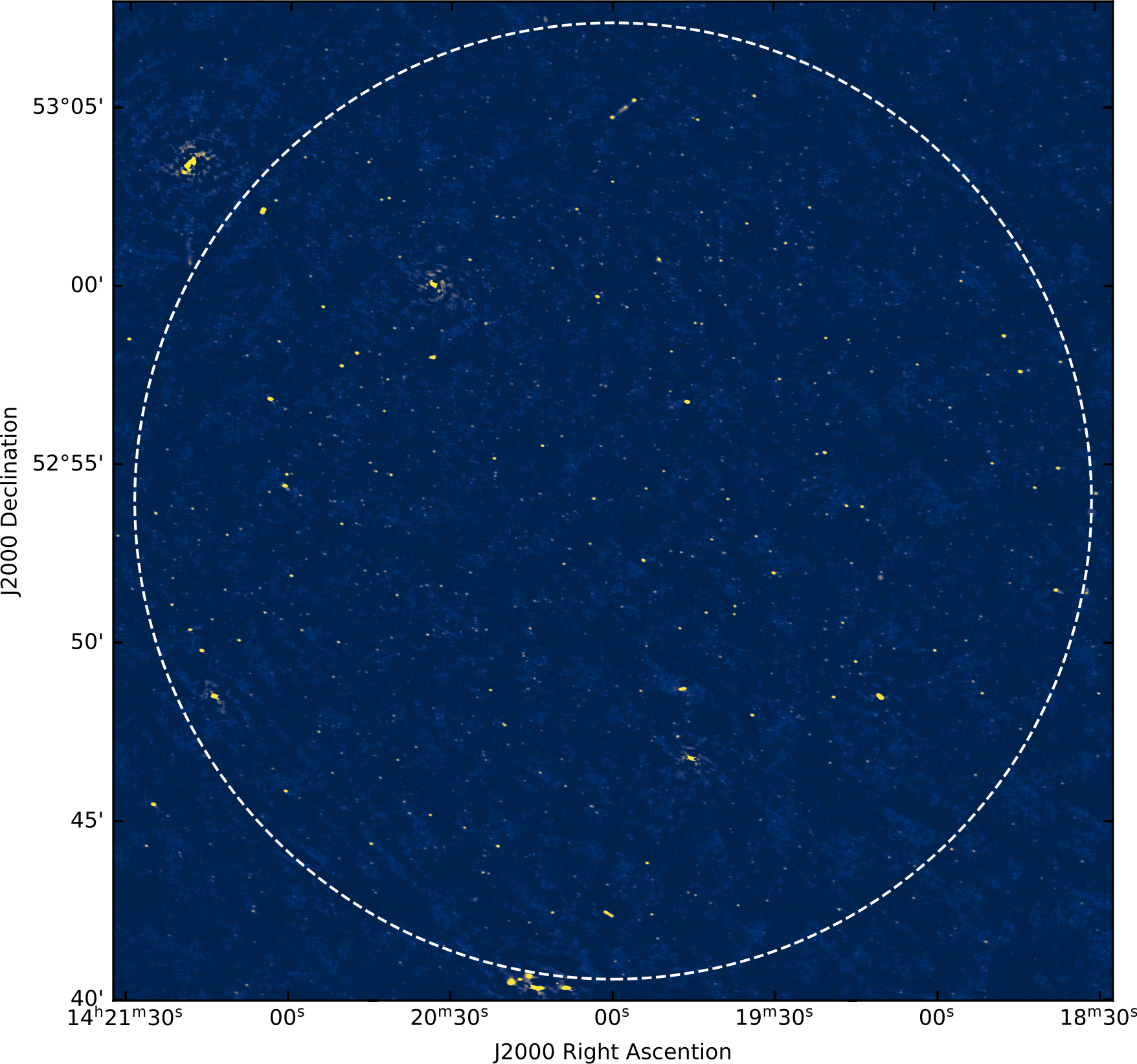}
\caption{The GMRT 1.2~GHz continuum image of the EGS. The white dashed circle indicates the FWHM of the GMRT primary beam at 1.2~GHz. The image has not been corrected for the response of the primary beam. The colour scale has been saturated at $100 \; \mu$Jy, so that faint sources and systematic features are more easily visible. The RMS noise in the central regions is $\approx 2.0 \; \mu$Jy~Beam$^{-1}$.  
}
\label{fig:egscont}
\end{center}
\end{figure}

Our final continuum image of the EGS, at the central frequency of 1.2~GHz, was made by combining the self-calibrated and channel-averaged visibilities of the four 120-MHz sub-bands. The wideband imaging was carried out with the {\sc casa} package \citep[Common Astronomy Software Applications\footnote{http://casa.nrao.edu};][]{casa22}, to make use of the multi-frequency synthesis and w-projection algorithms \citep{cornwell08,rau11aa}. The task {\sc tclean} was used to image an $\approx 1^{\circ}\times 1^{\circ}$ area, using Briggs weighting with robust parameter~$=-0.5$ \citep{briggs95}, and the w-projection algorithm \citep{cornwell08} with $\approx$700 w-planes.  Deconvolution was carried out with the multi-scale multi-frequency synthesis algorithm \citep{rau11aa}, to appropriately handle the large fractional bandwidth. 
After the first round of imaging, the visibilities were self-calibrated in amplitude and phase, to bring the different sub-bands to the same flux density scale. The final continuum image was made with the self-calibrated visibilities, and has a synthesized beam FWHM of $\approx 2\farcs5 \times 2\farcs3$ and an RMS noise of $\approx 2.0 \, \mu$Jy~beam$^{-1}$ near the centre of the field. This is the deepest radio continuum image of the EGS so far; for comparison, the VLA 1.4~GHz image of the EGS has an RMS noise of $\approx 10\, \mu$Jy~Beam$^{-1}$ and an angular resolution of $\approx 3\farcs8$ \citep{ivison07}.

Figure~\ref{fig:egscont} shows the GMRT 1.2~GHz continuum image of the EGS, with the FWHM of the primary beam shown as the dashed white circle. Note that the image has not been corrected for the shape of the GMRT primary beam. More than 2,500 radio sources are detected at $\geq 5\sigma$ significance within the FWHM of the GMRT primary beam; {these will be characterized and discussed in a future work}.

\begin{figure*}
\begin{center}
\includegraphics[width=0.495\linewidth]{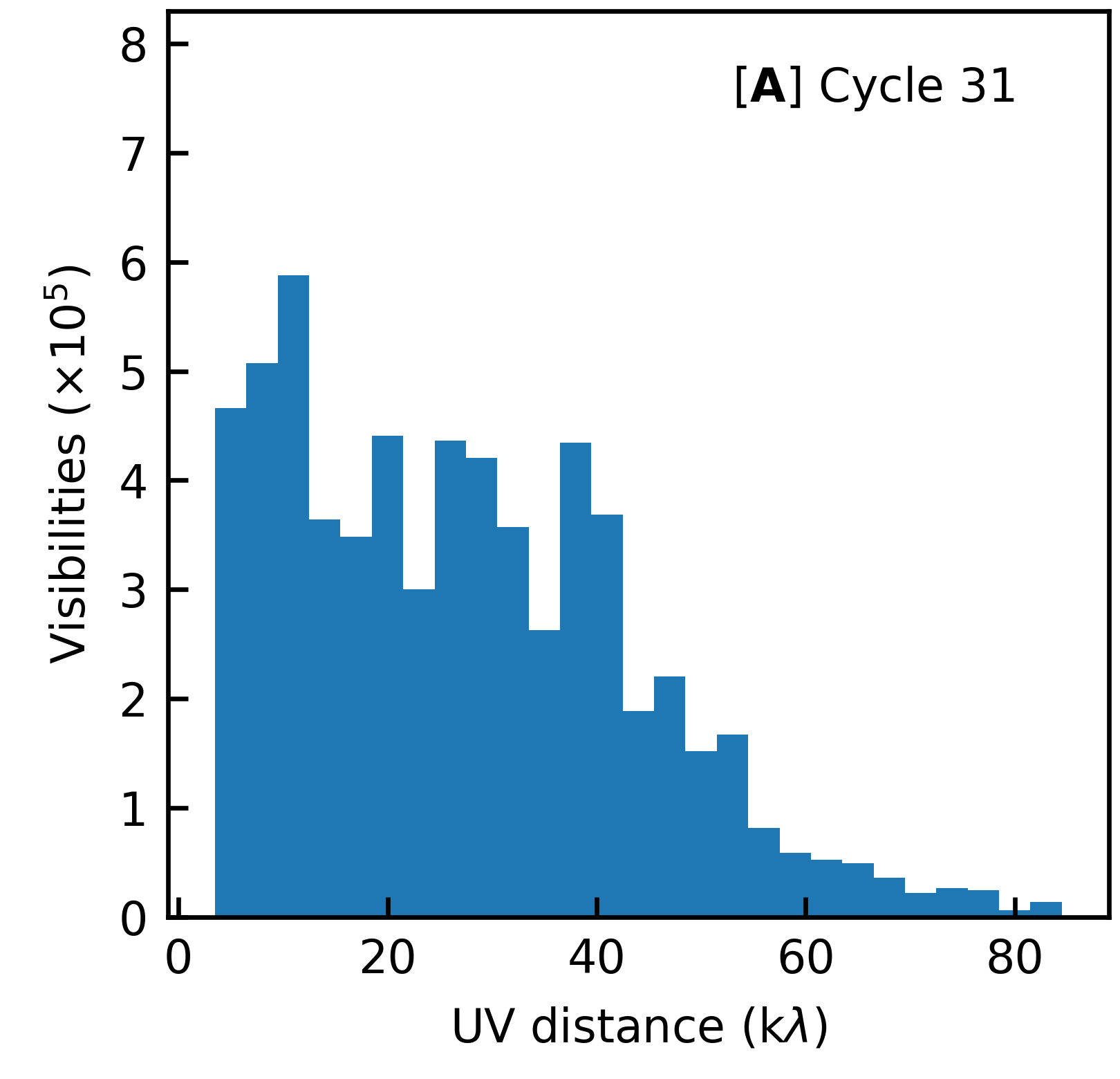}
\includegraphics[width=0.495\linewidth]{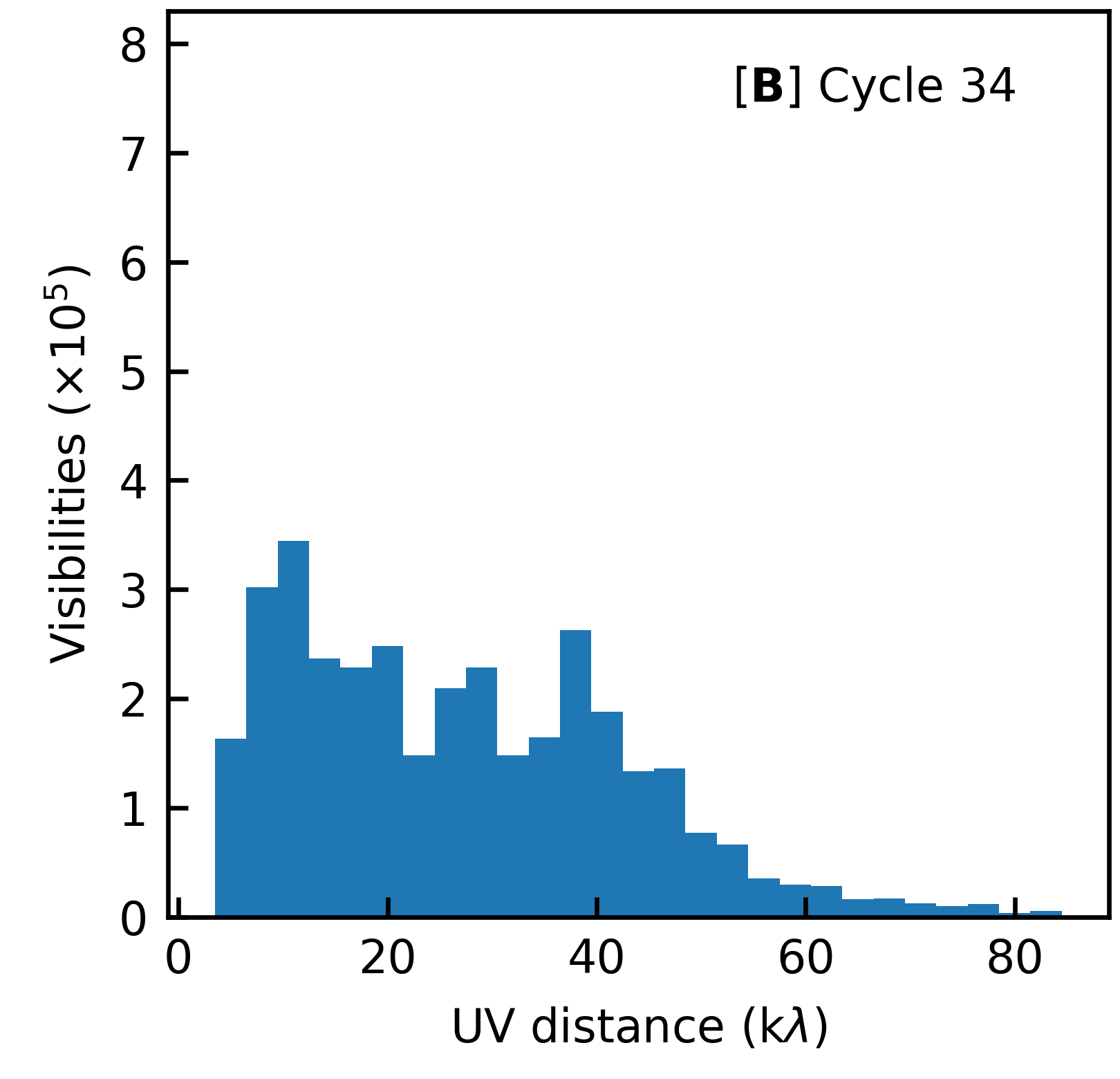}
\includegraphics[width=0.495\linewidth]{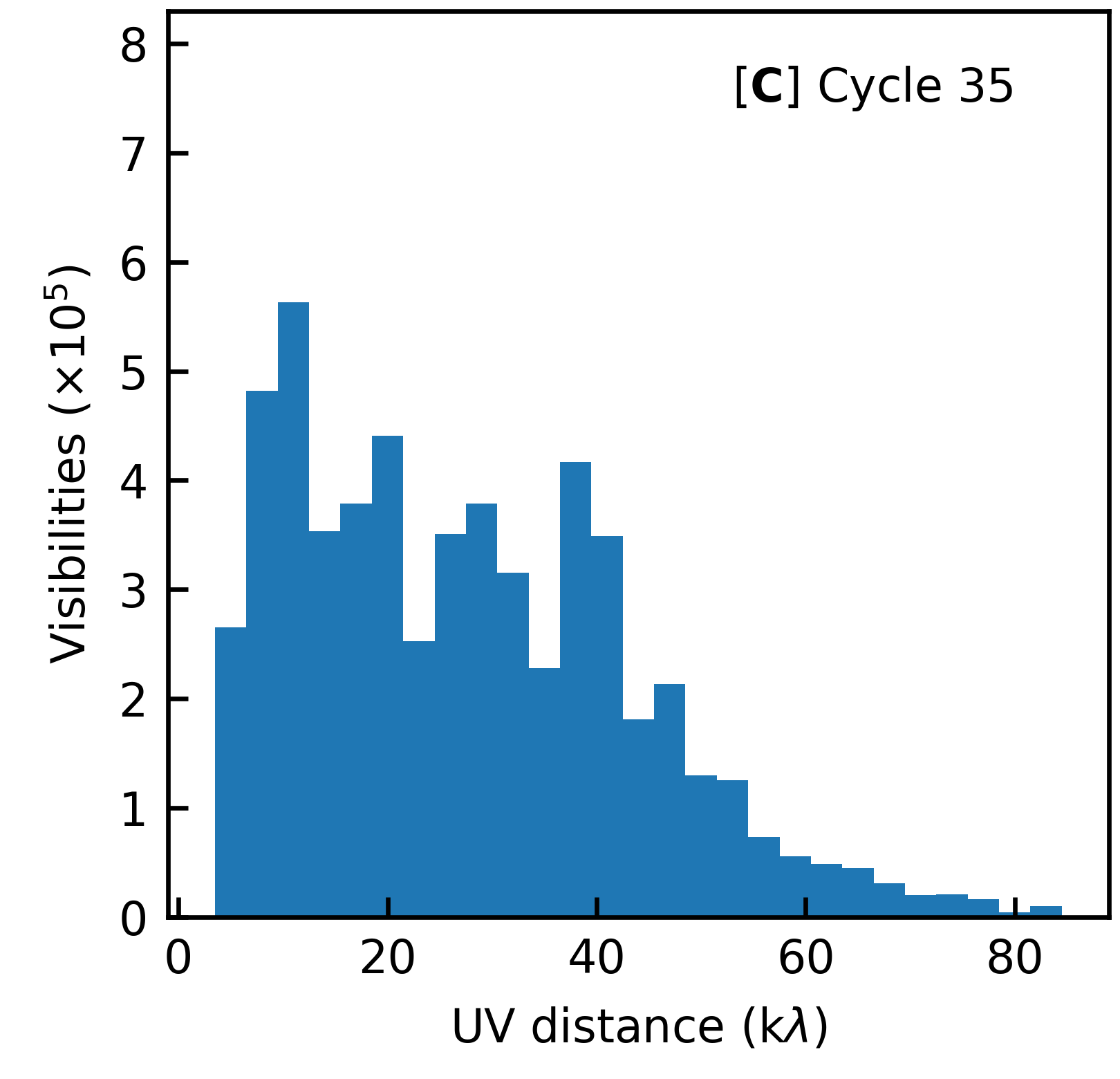}
\includegraphics[width=0.495\linewidth]{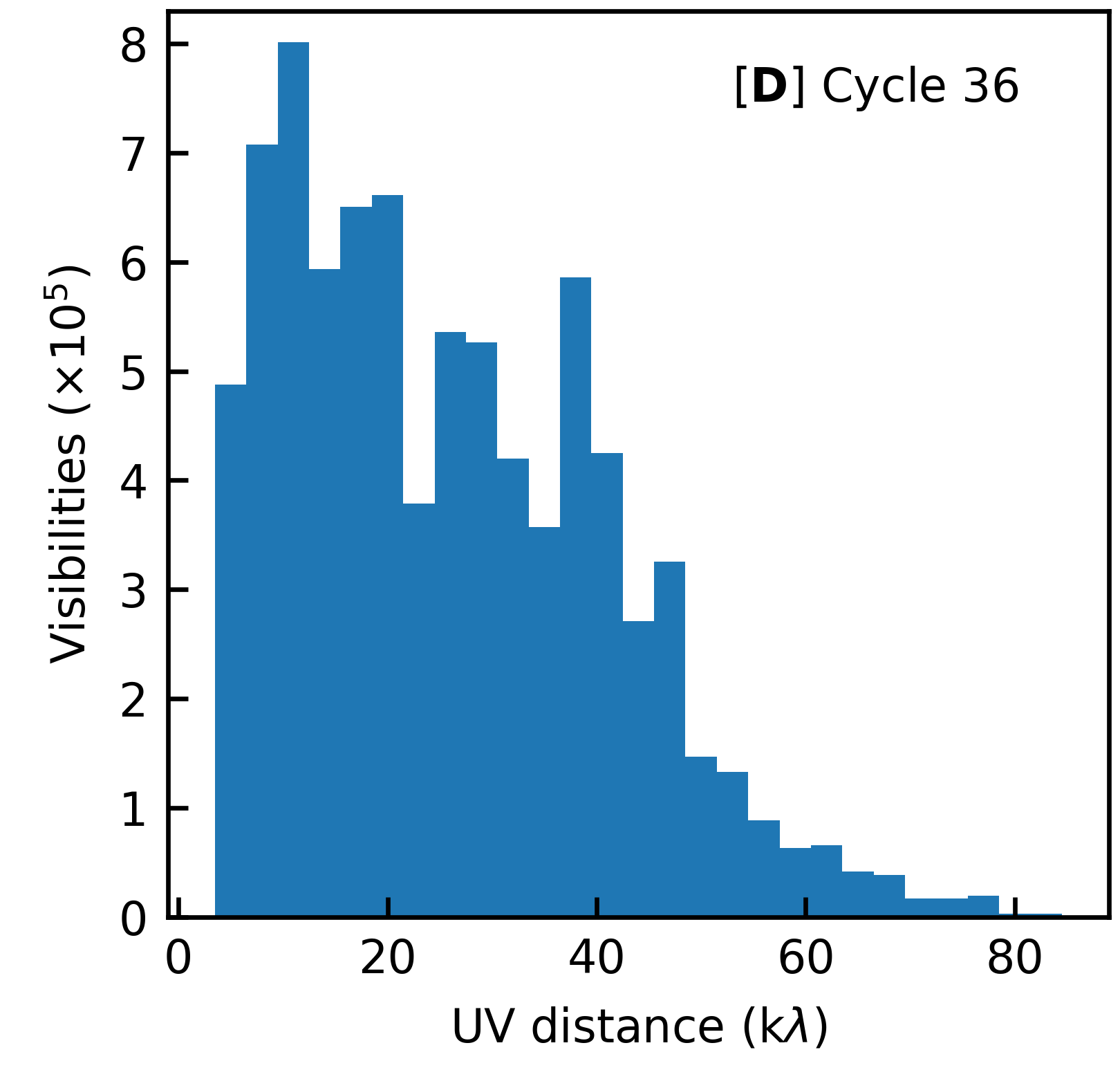}
\caption{{Histograms of the U-V distribution, in a single frequency channel at 1050~MHz, for the four observing cycles. Note that the central-square baselines, $<3.5$ k$\lambda$ at this frequency, were entirely excised in the analysis.} 
\label{fig:uvcycles}}
\end{center}
\end{figure*}

\subsection{Spectral Line Imaging}
\label{sec:specube}

The final GMRT spectral cubes of the EGS were made from the visibilities of the four 120-MHz sub-bands. First, the antenna-based gains obtained from the self-calibration of the channel-averaged data of each sub-band were applied to the corresponding spectral visibilities (at a frequency resolution of $\approx 97.5$~kHz). Next, the continuum image of each sub-band was subtracted from the calibrated spectral visibilities. The residual visibilities were then inspected for the presence of low-level RFI, using the above automated routines, and any RFI-affected data were edited out. The {\sc casa} task {\sc tclean} was then used to make spectral data cubes for each 120-MHz sub-band, separately for each observing cycle. This was done to ensure that frequency channels affected by intermittent RFI in one cycle might still be usable in the cubes from the other cycles. Baselines between the central-square antennas were excluded, partly because these are more affected by RFI and partly because these were affected by a known cross-talk issue during Cycles 34--36. We note that the exclusion of the central-square baselines leads to a loss of sensitivity to extended/diffuse \hii\ emission on angular scales $\gtrsim 40"$, corresponding to spatial scales $\gtrsim 130$~kpc for $z \gtrsim 0.2$. {For each observing cycle, a histogram of the final U-V coverage as a function of baseline length in a single frequency channel at 1050~MHz is shown in Figure~\ref{fig:uvcycles}.}

The spectral cubes were made in the barycentric frame, with a channel width of 97.5~kHz, robust weighting \citep[robust parameter~$=+0.5$; ][]{briggs95}, and a Gaussian taper at $60-100$~k$\lambda$ for the different sub-bands, to ensure that the point-spread function is well-behaved. Each cube has a pixel size of $0\farcs5$ and an angular extent of $\approx 0.8^{\circ}\times 0.8^{\circ}$. The cubes were made using the w-projection algorithm \citep{cornwell08}, to accurately handle the large imaging area. The array point-spread function was not deconvolved from the cubes during the imaging process, i.e. these are ``dirty'' cubes.

While spectral cubes were made from the data from the entire frequency range, $\approx 980-1370$~MHz, i.e. all four 120-MHz sub-bands, the frequency range $\approx 1220-1300$~MHz was essentially wiped out by RFI, mostly from satellites. Further, the frequency range $\nu > 1300$~MHz corresponds to $z \lesssim 0.09$ for redshifted \hii\ emission, where the exclusion of the GMRT central-square baselines results in a very low sensitivity on scales $\gtrsim 60$~kpc. We hence choose to focus on the frequency range $980$~MHz~$- 1220$~MHz for the rest of this paper.

\subsection{Spectral Sensitivity}
\label{sec:sens}

\begin{figure}
\begin{center}
\includegraphics[width=1.0\textwidth]{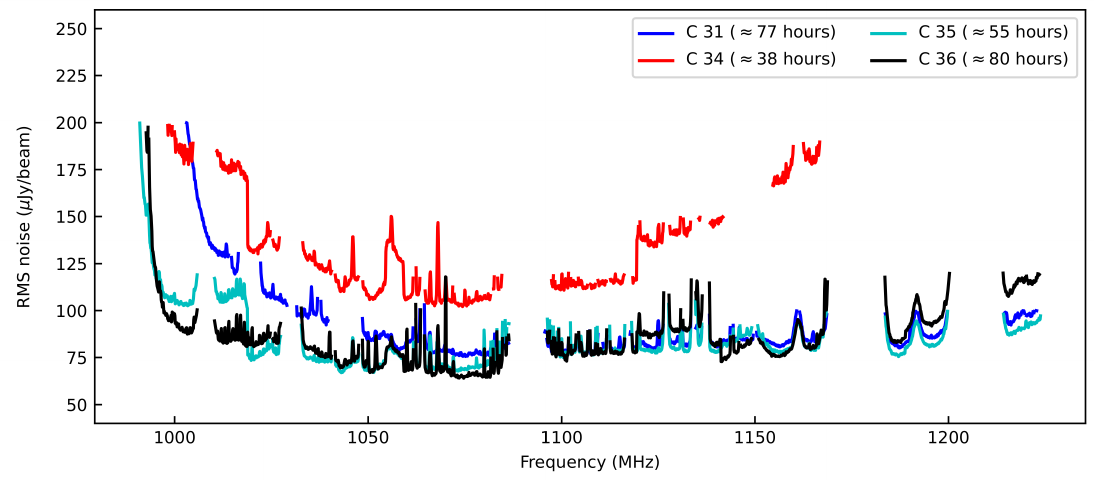}
\caption{The RMS noise per 97.5-kHz channels as a function of frequency in the spectral cubes from the four observing cycles. Frequency channels affected by the presence of persistent RFI have been blanked. In Cycle~31, the frequency coverage was 1000 -- 1400 MHz (see Table~\ref{tab_observations}), which led to a sharp decline in the sensitivity below $\approx 1020$~MHz. The data of Cycle~34 had a significant fraction of baselines affected by RFI near 1000~MHz and 1200~MHz, which caused a drop in sensitivity below $\approx 1020$~MHz and above $\approx 1120$~MHz.   
}
\label{fig:chan-noise}
\end{center}
\end{figure}

Figure~\ref{fig:chan-noise} shows the image-plane RMS noise per 97.5~kHz channel across the frequency range $\approx 980 - 1220$~MHz, separately for each observing cycle. Frequency ranges affected by RFI have been blanked out. For Cycles~34--36, the increase in the RMS noise below $\approx 1000$~MHz is due to the declining sensitivity of the Band-5 receivers. For Cycle~31, the RMS noise increase occurs at a slightly higher frequency, due to the different tuning and frequency coverage. {The RMS noise in the spectral cubes varies with observing cycle depending on multiple factors: on-source integration time, availability of antennas, and the RFI environment.} The higher RMS noise in Cycle~34 is primarily due to the significantly lower on-source time than in the other cycles, and partly due to the increased RFI (and hence increased data loss) at frequencies $\lesssim 1020$~MHz and $\gtrsim 1120$~MHz. {The data of cycle~35 reach roughly the same sensitivity (at frequencies $\gtrsim 1020$~MHz) as that of the data of cycles~31 and 36 despite having significantly less on-source time because, on average, fewer antennas were unavailable or affected by RFI in cycle~35 compared to cycles~31 and 36.} We note that the RMS noise per 97.5~kHz channel in the spectral cubes from Cycles 31, 35, and 36 is $\lesssim 100 \: \mu$Jy~Beam$^{-1}$ for frequencies $\gtrsim 1020$~MHz. 

\begin{figure}
\begin{center}
\includegraphics[width=1.0\textwidth]{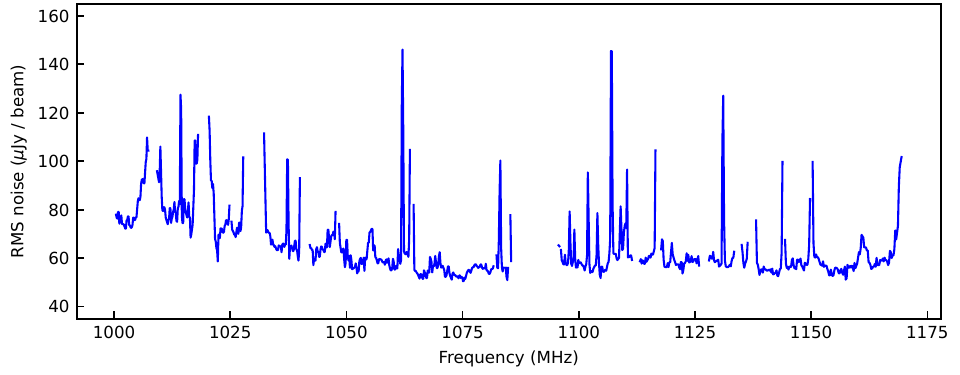}
\caption{The RMS noise per 97.5-kHz channel as a function of frequency in the final spectral cube, at an angular resolution of $4\farcs3/\nu_{\rm GHz}$.
}
\label{fig:freq_sensitivity}
\end{center}
\end{figure}

\begin{figure}
\begin{center}
\includegraphics[width=0.99\linewidth]{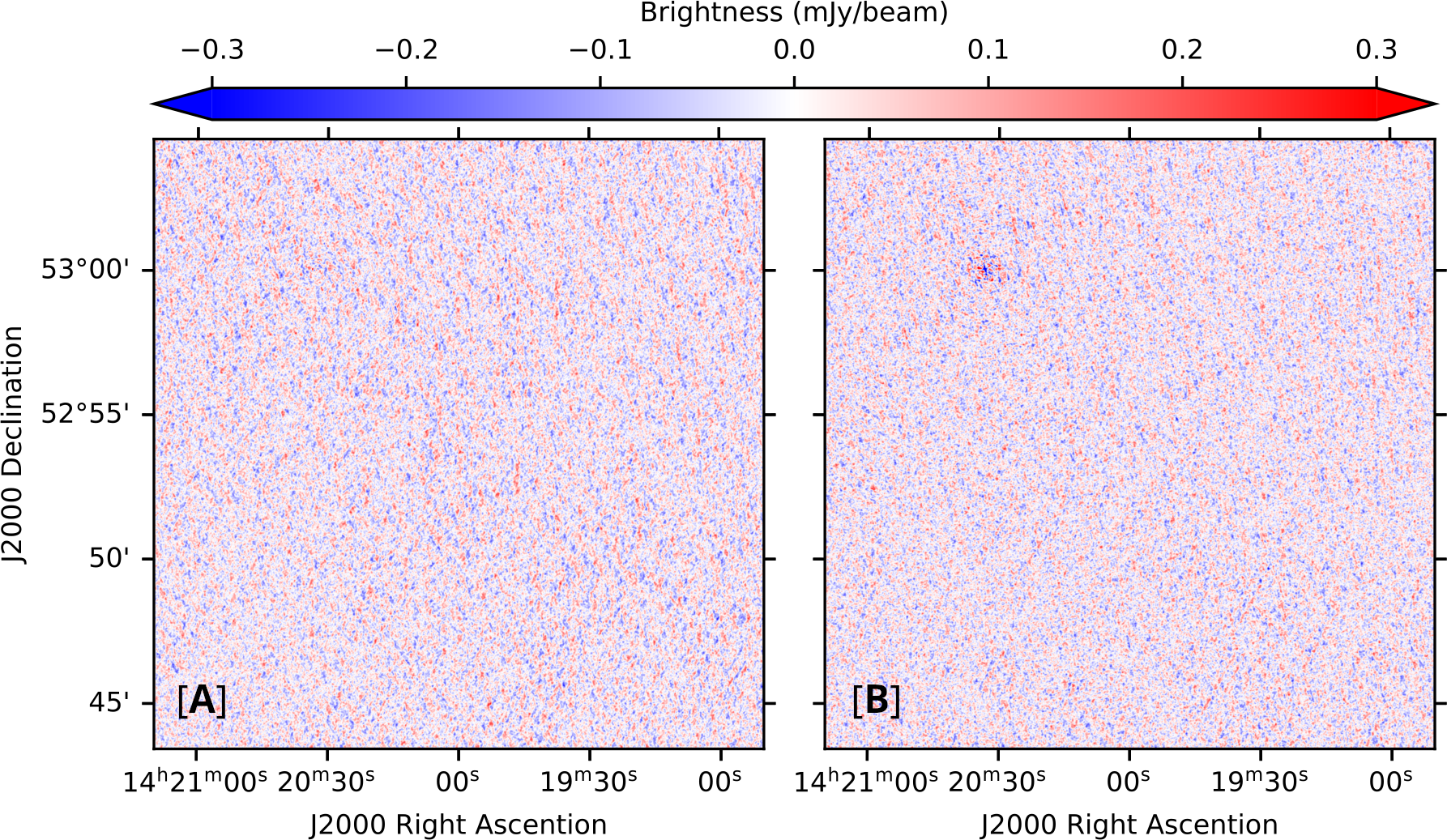}
\caption{{Representative 97.5-kHz frequency planes of the final EGS spectral cube at [A]~1050~MHz and [B]~1125~MHz. The RMS noise on both planes is $\approx 60 \: \mu$Jy~Beam$^{-1}$.}}
\label{fig:egscubeslice}
\end{center}
\end{figure}

\begin{figure}
\begin{center}
\includegraphics[width=1.0\textwidth]{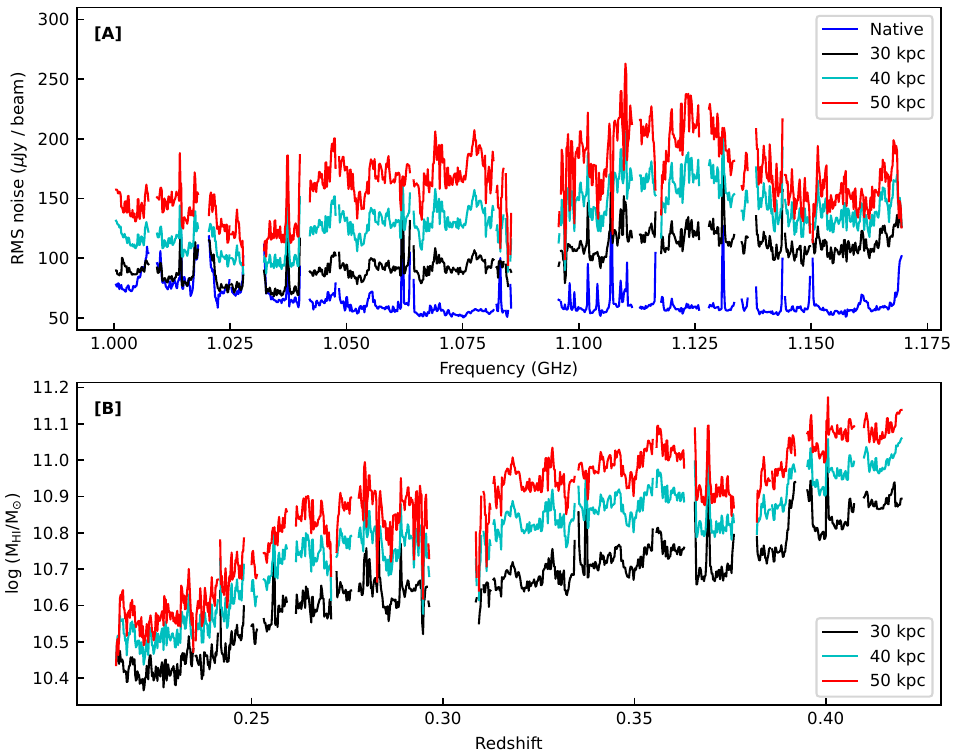}
\caption{[A, {top}] The RMS noise (in 97.5-kHz channels) as a function of frequency in the spectral cubes at {the native resolution (blue), and at fixed} spatial resolutions of 30~kpc (black), 40~kpc (cyan), and 50~kpc (red). {Note that the native resolution varies with frequency.} [B, {bottom}] The $5\sigma$ \hi\ mass sensitivity as a function of redshift at the spatial resolutions of the top panel, assuming a line FWHM of 200~\kms\ and spatially unresolved \hii\ emission.   
}
\label{fig:chan-sensitivity}
\end{center}
\end{figure}

The native angular resolution (geometric mean of the FWHMs of the major and the minor axes of the synthesized beam) of the spectral cubes varies from $\approx 2.5''$ at 1220 MHz to $\approx 3.6''$ at 980 MHz. We note that this angular resolution corresponds to spatial resolutions of $\approx 10$~kpc at $z\approx 0.2$ and $\approx 15$~kpc at $z = 0.4$, smaller than the expected \hi\ diameter of massive galaxies \citep[e.g.][]{wang16mnras}. However, convolving the cubes to coarser angular resolutions implies a reduction in the sensitivity due to downweighting of the longer GMRT baselines. For example, to achieve a spatial resolution of $\approx 40$~kpc at $z = 0.35$, one would have to exclude baselines $\gtrsim 20 \, {\rm k}\lambda$, which would result in roughly a doubling of the spectral RMS noise, compared to the RMS noise at the native angular resolution.

We averaged the spectral cubes from the four observing cycles in the image plane to construct the final spectral cube. The synthesized beams of the cubes from the different observing cycles are slightly different (see Table~\ref{tab_observations}) due to differences in the working antennas, data editing due to RFI, etc. We hence convolved all four cubes to a common circular Gaussian beam of FWHM~$= 4.3''/\nu_{\rm GHz}$, where $\nu_{\rm GHz}$ is the frequency in units of GHz. This was done in order to preserve the frequency dependence of the size of the synthesized beam. Following the convolution, the four convolved spectral cubes were averaged, pixel by pixel, with weights proportional to the on-source integration time. The RMS noise in this final spectral cube at the native angular resolution is shown as a function of frequency in Figure~\ref{fig:freq_sensitivity}. {Representative frequency planes of the final spectral cube are shown in Figure~\ref{fig:egscubeslice}.}

We further separately convolved each of the four spectral cubes to spatial resolutions of 30~kpc, 40~kpc, and 50~kpc, and averaged the four smoothed cubes together (again with weights proportional to the on-source time), to produce a final cube at each of the above spatial resolutions, at a velocity resolution of 30~\kms\ (see Section~\ref{sec:subcubes}). The RMS noise per 30~\kms\ channel in each of these smoothed cubes is shown (red, cyan, and black curves) in Figure~\ref{fig:chan-sensitivity}[A]. It is clear that the RMS noise is significantly higher in the cubes at the smoothed resolutions, especially at the higher frequencies, $\nu\approx 1.2$~GHz. In passing, we emphasize that both the \hii\ stacking analysis and the searches for \hii\ emission from individual galaxies will be done using the smoothed cubes. 

Finally, Figure~\ref{fig:chan-sensitivity}[B] shows the 5-$\sigma$ \hi\ mass sensitivity as a function of redshift for spatially-unresolved \hii\ emission at the centre of the field, at the three smoothed spatial resolutions, for an assumed line FWHM of 200~\kms. The $5\sigma$ \hi\ mass sensitivity is $\approx 9.3 \times 10^{10} \; M_\odot$ at $z = 0.4$ at a spatial resolution of 50~kpc.

\section{\hii\ Stacking: The Galaxy Sample}
\label{sec:stacking}

\subsection{The Sample: Blue Star-forming Galaxies with Accurate  Spectroscopic Redshifts}
\label{sec:sample}

There are three broad science goals of our GMRT \hii\ survey of the EGS: (1)~searches for \hii\ emission from galaxies with known spectroscopic redshifts, (2)~stacking of the \hii\ emission signals from galaxies with accurate spectroscopic redshifts, to to measure the average \hi\ properties of the population, and (3)~unbiased \hii\ emission searches, for galaxies without known spectroscopic redshifts. For the first two science goals, we know the spectroscopic redshifts of the individual galaxies from the DEEP2, DEEP3, or DESI surveys \citep{newman13apjs,cooper11apjs,desi25}, and can hence simply extract sub-cubes for each galaxy, centred on its position and velocity, for each observing cycle. We can then obtain the final spectral cube for each galaxy by combining the sub-cubes from the four observing cycles, with appropriate weights. For searches for \hii\ emission from individual galaxies, we included all galaxies with DEEP2/DEEP3/DESI spectroscopic redshifts in the range $0.2 \leq z \leq 0.42$ and lying within the FWHM of the GMRT Band-5 primary beam at the redshifted \hii\ line frequency. Here, the lower redshift limit is due to the approximate redshift edge of the DEEP2 and DEEP3 surveys, while the upper redshift limit comes from the GMRT frequency coverage. Further, we excluded galaxies lying beyond the FWHM of the GMRT primary beam, as systematic effects are significantly higher outside the FWHM of the primary beam. The search for \hii\ emission from individual galaxies will be described elsewhere (Bera et al., in prep.).

{\hii\ stacking studies have two critical requirements: (1)~the redshift accuracy must be significantly smaller than the width of the \hii\ emission signal from each galaxy, so as to allow accurate velocity alignment of the \hii\ emission signals of the sample, and (2)~a uniform, well-defined galaxy sample, so that the stacking results lend themselves to meaningful interpretation.}
The DEEP2 survey uniformly targetted galaxies with $\rm R_{AB} \leq 24.1$\footnote{{$\rm R_{AB}$ is the apparent R-band magnitude in the AB magnitude system \citep{oke74apjs,coil04apj}.}}   over a $16' \times 125'$ area centred on the EGS \citep{newman13apjs}. {In the case of the DEEP3 survey which covered a $15' \times 60'$ area centred on the EGS \citep{cooper12mnras}, the main selection criterion was the same as that of the DEEP2 survey, i.e. $\rm R_{AB} \leq 24.1$, but DEEP3 also used two additional criteria, including fainter galaxies with $\rm R_{AB} \leq 25.5$ and interesting objects identified in AEGIS studies.  In our redshift range of interest, the vast majority of the DEEP3 galaxies also satisfy $\rm R_{AB} \leq 24.1$. Specifically, there were a total of 990 DEEP2 and DEEP3 galaxies in our full sample, with $0.2 \leq z \leq 0.42$ and lying within the FWHM of the GMRT primary beam at the redshifted \hii\ line frequency, of which 95\% satisfy $\rm R_{AB} \leq 24.1$. Both surveys thus have relatively simple galaxy selection criteria with well-characterized completeness; the target sampling rate for $\rm R_{AB} \leq 24.1$ is $\approx 90$\% over most of the GMRT field of view \citep{cooper12mnras}.}  Conversely, the primary DESI galaxy surveys at $z \lesssim 0.5$ are the Bright Galaxy Survey, the Luminous Red Galaxy survey, and the Emission-Line Galaxy survey, each of which have very different selection criteria, and DESI also obtained spectroscopy for a number of galaxies via secondary programmes \citep[e.g.][]{desi25}. There were 193 DESI-DR1 galaxies lying within the FWHM of the GMRT primary beam at the redshifted \hii\ line frequency, and with $0.2 \leq z \leq 0.42$. Given the complicated DESI galaxy selection function, and the fact that the number of DESI-DR1 galaxies within the GMRT primary beam and frequency coverage is relatively small, we chose to restrict our present \hii\ stacking analysis to the DEEP2 and DEEP3 galaxies.  

Besides the basic requirements of including galaxies lying within the GMRT primary beam and having a spectroscopic redshift in the range $0.2 \leq z \leq 0.42$, we used the following additional criteria to construct the galaxy sample for the \hii\ stacking experiment.

\begin{enumerate}
    \item[I.] Galaxies in the DEEP2/DEEP3 catalogs having spectroscopic redshifts with redshift quality code $\geq 3$ \citep{cooper11apjs,newman13apjs}. There are 838 such galaxies at $0.2 \leq z \leq 0.42$ located within the FWHM of the GMRT 
    primary beam at their redshifted \hii\ line frequencies.
    
    \item[II.] {We used an absolute magnitude threshold $\rm{M_B} \leq -16$ to exclude a small number (30) of faint galaxies in the tail of the distribution. Applying this threshold yielded 808 galaxies with $\rm{M_B} \leq -16$ in the sample.} We emphasize that the sample is not complete down to this absolute magnitude limit. The DEEP2 selection criterion ($\rm R_{AB} \leq 24.1$) is equivalent to $M_B \leq -16$ at $z \approx 0.2$ and $M_B \leq -18$ at $z \approx 0.42$ for typical optical colours of blue galaxies in the sample.    
    
    \item[III.] The presence of an active galactic nucleus (AGN) could affect the gas properties of the host galaxy and, for radio-loud AGNs, could also give rise to associated \hii\ absorption, which would affect the stacked \hii\ emission profile. We hence excluded the 83 galaxies identified as AGN hosts in the DEEP2/DEEP3 catalogs \citep[based on the optical spectra; ][]{cooper11apjs,newman13apjs}. Further, we also excluded a single galaxy that was individually detected in our 1.2~GHz radio continuum image with $\rm L_{1.4\;GHz}\geq 2\times 10^{23} \;W\;Hz^{-1}$, as radio luminosities above this threshold predominantly arise from radio-loud AGNs \citep[e.g.][]{condon02aj}. A total of 84 galaxies were thus excluded due to the presence of an AGN.

    \item[IV.] We restricted our primary sample to blue, star-forming galaxies, using the following colour criterion \citep{coil08apj}
    \begin{equation}
    (U-B) + 0.032(M_B+21.62) - 1.035 < 0.
    \end{equation} 
    This yielded a sample of 623 blue, star-forming galaxies as the main
    \hii\ stacking sample. 

    In passing, we note that we also stacked the \hii\ emission signals of the 101 ``red'' galaxies (based on the above colour criterion). These will be discussed separately below.

\end{enumerate}

\subsection{The \hii\ sub-cubes}
\label{sec:subcubes}

For each galaxy, and each observing cycle, we extracted a sub-cube from the full spectral cube centred on the galaxy position and redshifted \hii\ line frequency, with an angular size of $\approx 3' \times 3'$ and frequency span of $\approx 20$~MHz. There are hence four sub-cubes, one from each observing cycle, for each individual galaxy in our sample. The four sub-cubes associated with each galaxy were treated independently in our analysis, so that any systematic effect present in the data from one observing cycle would not lead to exclusion of the galaxy from our final sample, as long as the data from some of the other observing cycles are clean. 

Next, it has long been known that the \hi\ diameter of a galaxy is related to its \hi\ mass, with more massive galaxies having larger \hi\ diameters \citep[e.g.][]{broeils97aa,wang16mnras}. In addition, the variation of the angular diameter distance with redshift\footnote{$1\farcs0$ corresponds to a spatial size of $\approx 3.3$~kpc at $z = 0.20$, and $\approx 5.5$~kpc at $z=0.42$.} over the redshift range $0.2 - 0.42$ implies that a given spatial diameter corresponds to different angular diameters for galaxies at different redshifts. Thus, the angular extent of the \hii\ emission from individual galaxies is expected to depend on both their \hi\ mass and redshift. As such, the optimum angular (or spatial) resolution for an \hii\ stacking analysis is not {\it a priori} known. Using too fine a resolution would resolve out part of the \hii\ emission, especially for the more massive galaxies and for galaxies at lower redshifts, leading to an under-estimation of the average \hi\ mass of the sample. Conversely, using too coarse a resolution would downweight the longer GMRT baselines, {thus yielding a higher RMS noise (in flux density units)} and lowering the sensitivity to the stacked \hii\ emission signal\footnote{{Note that the stacked \hii\ emission signal is unresolved, and it is hence the RMS noise in flux density units that determines the sensitivity of such \hii\ stacking experiments.}}. We hence determined the optimum resolution by carrying out the \hii\ stacking analysis at spatial resolutions of 30~kpc, 40~kpc and 50~kpc\footnote{We did not use coarser spatial resolutions because, as discussed in Section~\ref{sec:sens}, the RMS noise in the cubes increases steeply for resolutions $\gtrsim 60$~kpc} \citep[see also the discussion in][]{chowdhury22apj}.

For each of the above target spatial resolutions, the sub-cube of each galaxy of the sample was first convolved with a 2-D circular Gaussian function of the appropriate FWHM to produce the desired spatial resolution at the redshift of the galaxy. Each sub-cube was then appropriately normalized (to conserve the total flux density), such that the peak of its point-spread function remains unity on being convolved with the same 2-D Gaussian function. 

Each sub-cube was then spectrally interpolated to a common velocity resolution of 30~\kms\ and spatially re-gridded to a uniform pixel size of 5~kpc at the galaxy redshift. For each galaxy, the final sub-cubes were restricted to a spatial range of 500~kpc~$\times 500$~kpc and a velocity range of $\pm 1000$~\kms, centred on the galaxy position and redshift, respectively. Finally, a second-order polynomial was fitted to each spatial pixel of each sub-cube, excluding the central $\pm 200$~\kms\ (to exclude any putative \hii\ emission), and subtracted out, in order to ensure a flat spectral baseline. 

\begin{figure}
\begin{center}
\includegraphics[width=0.7\linewidth]{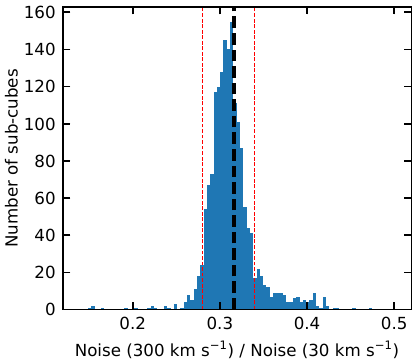}
\caption{Distribution of the ratio of the RMS noise at velocity resolutions of 300~\kms\ and 30~\kms\ in the \hii\ spectra. The thick dashed vertical line shows the theoretical value of ${1/\sqrt{10}}$, expected for uncorrelated noise. Sub-cubes with values of the ratio outside the range $[0.28, 0.34]$, shown by the thin red dashed vertical lines, were excluded from the \hii\ stacking analysis. See text for details.   
}
\label{fig:noiserat}
\end{center}
\end{figure}

The individual sub-cubes are in flux density ($F_{\nu}$) units, while the \hi\ mass of a galaxy is proportional to the \hii\ line luminosity. 
Our sample has a redshift range of $0.20 \leq z \leq 0.42$, implying that the luminosity distances ($d_L (z)$) of the galaxies vary by a factor $> 2$. We hence chose to carry out the stacking analysis in units of luminosity density ($L_{\nu}$), converting each individual sub-cube to  luminosity density via the relation
\begin{equation}
    L_{\nu} = 4\pi F_{\nu} d_L^2 (z) / (1+z),
\end{equation}
where $z$ is the galaxy redshift.

\begin{figure}
\begin{center}
\includegraphics[width=0.7\linewidth]{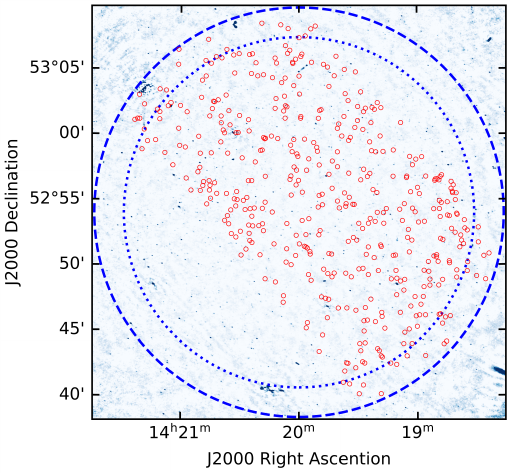}
\caption{The spatial positions of the 441 blue galaxies of our main \hii\ stacking sample (open circles) overlaid on our GMRT 1.2~GHz continuum image of the EGS (greyscale). The dashed and the dotted circles indicate the FWHMs of the GMRT primary beam at 1000~MHz and 1184~MHz, respectively (corresponding to the redshifted \hii\ line frequency at $z = 0.42$ and $z = 0.20$, respectively).
}
\label{fig:egslocs}
\end{center}
\end{figure}

\subsection{Statistical tests}
\label{sec:exbad}

The success of a stacking experiment depends critically on the assumption that the RMS noise on the stacked signal is inversely proportional to the square root of the number of stacked samples, i.e. that the RMS noise on the individual samples that will be stacked is approximately Gaussian in nature and uncorrelated. Unfortunately, for \hii\ stacking experiments, various systematic effects in the data cubes --- e.g. low-level RFI, deconvolution errors around bright continuum sources, etc --- may yield non-Gaussian contributions to the noise. We used a set of statistical tests to identify and exclude sub-cubes that are significantly affected by these systematic effects \citep[see also][]{chowdhury22apj}. The tests were carried out on spectra extracted from the central spatial pixel of each sub-cube at each spatial resolution. We excluded sub-cubes where the central spectrum showed one of the following properties from the stacking analysis: 
\begin{itemize}
    \item Any spectrum with an individual $> 5\sigma$ spectral feature at a velocity resolution of 30~\kms, where the RMS noise per channel was computed from a region excluding a circle of diameter 60~kpc at the centre of the cube. 

    \item Any spectrum with $> 60$\% of the channels lost due to RFI.

    \item Any spectrum giving a \textit{p}-value $< 0.001$ in a Kolmogorov-Smirnov test or an Anderson-Darling test. Here, the minimum acceptable \textit{p}-value was determined from a simulation of Gaussian spectra identical to the spectra of the sample in both number of spectra and number of spectral channels.

    \item Any spectrum where the ratio of the spectral RMS noise at a resolution of 300~\kms\ to that at a resolution of 30~\kms\ lies outside the range $[0.28, 0.34]$, indicating the presence of either RFI or spectral correlations \citep[see also][]{chowdhury22apj}. Note that the distribution of the above ratio, shown in Figure~\ref{fig:noiserat}, peaks around the expected value for uncorrelated noise (${1 / \sqrt{10}}$). Spectra lying in the tails of the distribution, outside the range bounded by the thin dashed lines, were excluded. 

\end{itemize}

We note that the above statistical tests were carried out independently for the sub-cubes at each spatial resolution (30, 40, 50~kpc) at which the \hii\ stacking was carried out. However, any sub-cubes found to be affected by systematic effects were excised at all resolutions. Thus, the number of sub-cubes, and galaxies, retained for the stacking analysis after the above exclusions was the same at all spatial resolutions.

\subsection{Spectral-line Source Confusion}
\label{sec:excon}

The presence of other galaxies in the vicinity of the target galaxies can result in ``source confusion'' \citep[see e.g.][]{jones16mnras,elson16mnras}. The \hii\ emission from a neighbouring galaxy, which overlaps in velocity and which lies within the angular resolution of the spectral cube, would appear to be coming from the target galaxy, causing us to overestimate its \hi\ mass. \hii\ stacking experiments are especially susceptible to source confusion, as one cannot inspect the \hii\ emission of individual galaxies to search for evidence of confusion. 

Fortunately, the spatial resolution of the final sub-cubes used in our stacking analysis is sufficiently high that source confusion is unlikely to have significant effects on the results. However, we attempted to reduce any possible source confusion at the outset, by identifying and excluding all galaxies with ``neighbours'' --- defined as galaxies with $\mb \leq -16$ (the approximate completeness limit at $z = 0.2$) and lying within a spatial resolution element and within $\pm 300$~\kms\ of the target galaxy --- from the stacking sample. 

\begin{figure}
\begin{center}
\includegraphics[width=0.49\linewidth]{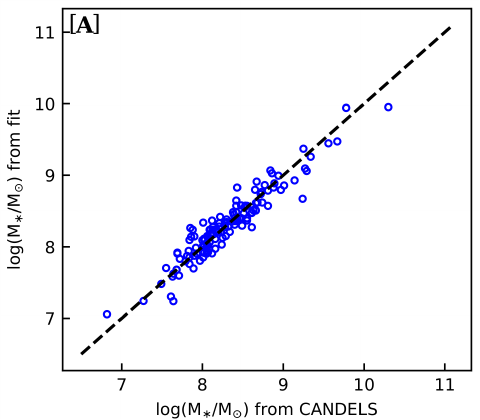}
\includegraphics[width=0.49\linewidth]{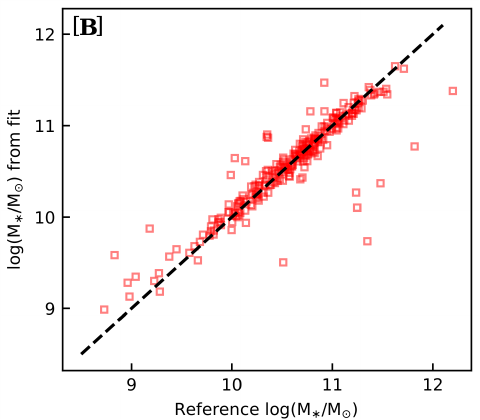}
\caption{[A] Stellar mass estimates using Equation~\ref{eqn_lsmfit} for the reference sample of 127 blue star-forming galaxies with CANDELS stellar mass estimates, plotted against their reference values from the CANDELS catalogue. [B] Stellar mass estimates for 252 red galaxies using Equation~\ref{eqn_lsmfit_red}, plotted against their reference values from \citet{bundy08agn}. The dashed line in both panels has a slope of unity.  
}
\label{fig:lsmfit}
\end{center}
\end{figure}

\subsection{Stellar Properties of the Sample}
\label{sec:finalsample}

After all exclusions, the final sample for the main \hii\ stacking analysis contains 1410 sub-cubes from 441 unique blue, star-forming galaxies with $M_B\leqslant -16$ at $0.20 \leq z \leq 0.42$, with a median redshift of $z_{\rm median} = 0.35$. {In passing, we note that only 7 of the 441 galaxies have $\rm R_{AB} > 24.1$.}

As shown in Figure~\ref{fig:egs}, part of the DEEP2 and DEEP3 survey areas is also covered by the CANDELS survey \citep{stefanon17apjs}. Only a subset of the galaxies in our sample have high-quality near-IR CANDELS photometry, and hence robust estimates of stellar mass from  fits to the spectral energy distribution \citep[SED; ][]{stefanon17apjs}. The stellar masses of the remaining galaxies were estimated from their absolute B-band magnitude ($M_B$) and the $U-B$ colour, using the following procedure \citep{weiner09apj,mostek12apj}.

Excluding AGN hosts and red galaxies, 127 blue star-forming galaxies of our sample feature in the CANDELS catalogue, for which SED-based stellar mass estimates are available from \citet{stefanon17apjs}. We used the CANDELS stellar mass estimates of this overlapping sample as reference values to derive  a redshift-dependent colour-magnitude based stellar mass estimator following the prescription of \citet{weiner09apj}; this yielded
\begin{equation}
    \log ( \mstar\ / \msun) = 1.39 (U-B) - 0.44 \, M_B - 2.1\,z + 0.84 \, .
    \label{eqn_lsmfit}
\end{equation}

\begin{figure*}
\begin{center}
\includegraphics[scale=1.1]{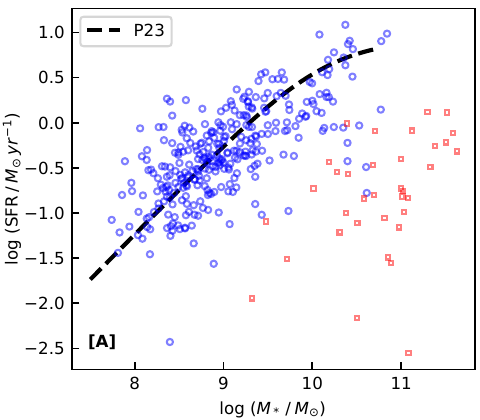}
\includegraphics[scale=1.1]{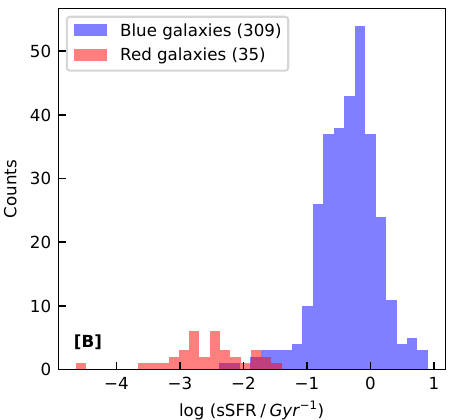}
\caption{{Star-formation properties of 309 blue galaxies and 35 red galaxies of the full sample, for which SFR estimates are available from the H$_{\alpha}$ or H$_{\beta}$ line luminosities. [A]~The H$_\alpha$/H$_\beta$-based SFR estimates plotted against stellar mass for blue galaxies (blue circles) and red galaxies (red squares) of the sample. The dashed curve (P23) represents the main-sequence relation of \citet{popesso23} at $z=0.35$. [B]~Distribution of the specific star-formation rate (sSFR) for the same subsamples of blue and red galaxies. }
}
\label{fig:msssfr}
\end{center}
\end{figure*}

Figure~\ref{fig:lsmfit}[A] shows the CANDELS stellar masses and the stellar masses inferred from the above relation, for the 127 reference galaxies. The RMS scatter in the logarithmic difference between the CANDELS stellar masses and the inferred stellar masses is $\approx 0.16$~dex. For the remaining galaxies of the sample, we combined the relation of Equation~\ref{eqn_lsmfit} with the known $\mb$ and $\rm (U-B)$ values to estimate their stellar masses. The stellar masses of the 441 blue galaxies of the sample lie in the range $\approx 10^{7} -  10^{10.5} \: \msun$. More than 90\% of the galaxies have stellar masses in the range $10^{8} - 10^{9.5} \: \msun$.

\begin{figure*}
\begin{center}
\includegraphics[width=1.0\textwidth]{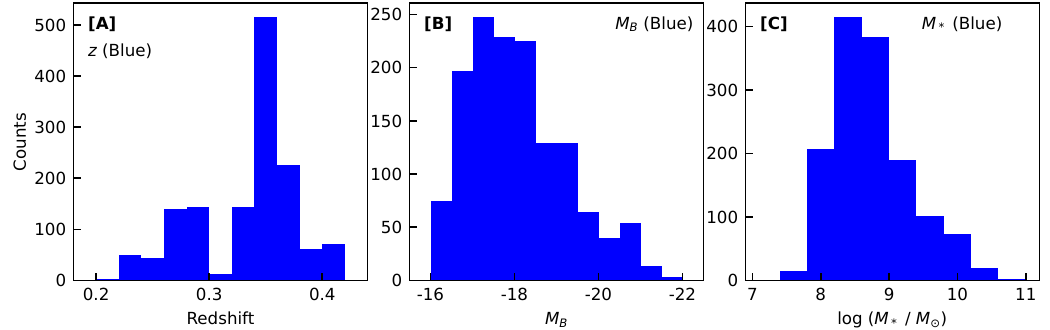}
\includegraphics[width=1.0\textwidth]{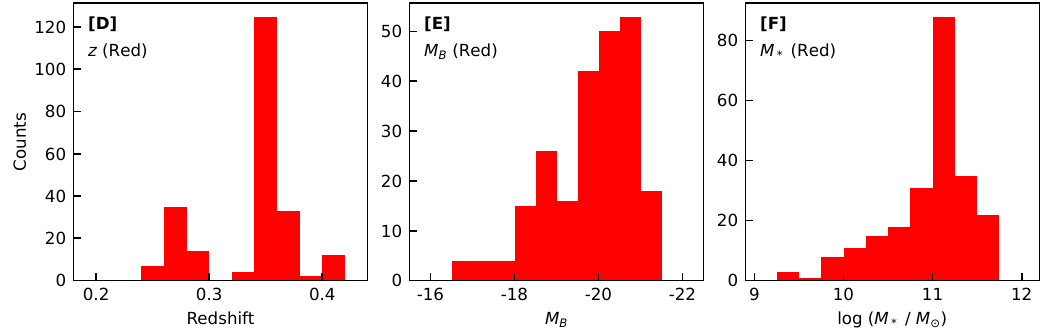}
\caption{{The top row shows the distributions of [A]~redshifts, [B]~absolute B-band magnitudes, and [C]~stellar masses of the 1410 subcubes from the 441 unique blue galaxies of our \hii\ stacking sample. The bottom row shows the distributions of the same quantities for the 232 subcubes of the 68 unique red galaxies.}}
\label{fig:sampzdist}
\end{center}
\end{figure*}

SFR estimates based on the H$_{\alpha}$ or H$_{\beta}$ line luminosities are available for 309 of the 623 blue galaxies of our full sample. These were obtained following the prescription of \citet{hopkins03apj}, without a correction for dust extinction (the SFR estimates were kindly provided by Benjamin J. Weiner). We note that our sample is dominated by low-mass galaxies with $\log (\mstar / \msun) \lesssim 9.5 $, for which dust extinction is unlikely to significantly affect the SFR estimates based on the H$_{\alpha}$ or H$_{\beta}$ line luminosities. {Figure~\ref{fig:msssfr}[A] shows that the SFRs of the above 309 galaxies, estimated from the H$\alpha$ or H$\beta$ line luminosities, are entirely consistent with the redshift-dependent main-sequence relation of \citet{popesso23} (with a typical scatter of $\approx 0.25$~dex), for the stellar mass range over which the main-sequence relations were measured [$\log (\mstar / \msun) \gtrsim 8.5 $]. The distribution of the specific star-formation rate (sSFR) of these galaxies, shown in Figure~\ref{fig:msssfr}[B]), is consistent with that of typical star-forming galaxies.} We hence conclude that our target galaxies are predominantly main-sequence galaxies at $0.20 \leq z\leq 0.42$.

The distributions of the redshifts, absolute B-band magnitudes, and stellar masses of the 1410 subcubes of the 441 galaxies of the sample are shown in the top three panels of  Figure~\ref{fig:sampzdist}. The median values of the absolute B-magnitudes and the stellar mass are $\rm M_{B,median} = -17.88$ and $\rm M_{\ast, median} = 4.55 \times 10^8 \: \msun$, respectively. We emphasize that our sample is not strictly complete in either stellar mass or B-band luminosity across its redshift range.

Finally, only 11 of the 101 red galaxies of our sample have stellar mass estimates in the CANDELS catalogue, and we were hence unable to calibrate a stellar mass estimator from their optical magnitudes and colours. However, \citet{bundy08agn} provide stellar mass estimates, based on Palomar K-band photometry, for 252 red EGS galaxies (excluding AGN hosts) with  $0.20 \leqslant z \leqslant 0.42$ and redshift quality code $\geqslant 3$. We used the stellar masses of this sample to calibrate a stellar mass estimator from their $\rm M_B$ and $\rm (U-B)$ values, similar to the approach for the blue galaxies. This yielded a best-fit stellar mass estimator 
\begin{equation}
    \log ( \mstar\ / \msun) = 1.36\, (U-B) - 0.39 \, M_B - 0.28 \, z + 1.79 \; ,
    \label{eqn_lsmfit_red}
\end{equation}
for the red galaxies. Figure~\ref{fig:lsmfit}[B] shows the stellar masses from \citet{bundy08agn} and the stellar masses inferred from Equation~\ref{eqn_lsmfit_red}, for the 252 red galaxies. The RMS scatter  in the logarithmic difference between the stellar masses of \citet{bundy08agn} and the inferred stellar masses from the estimator in Equation~\ref{eqn_lsmfit_red} is $\approx 0.24$~dex. {The 35 red galaxies with SFR estimates from the H$_\alpha$ or H$_\beta$ line luminosities are also shown in the two panels of Figure~\ref{fig:msssfr}: it is clear that the red galaxies lie well below the main-sequence relation at $z = 0.35$ and also that they have far lower sSFR values than the blue galaxies, consistent with their being a quenched population.}

{After all exclusions, the final sample of red galaxies contains 232 subcubes from 68 unique galaxies. The distributions of the redshifts, absolute B-band magnitudes, and stellar masses of these 232 subcubes of the 68 unique red galaxies are shown in the lower three panels of  Figure~\ref{fig:sampzdist}. The median values of the absolute B-magnitudes and the stellar masses of the red galaxies are $\rm M_{B,median} = -20.02 $ and $\rm M_{\ast, median} = 1.12 \times 10^{11} \: \msun$, respectively.}

\section{\hii\ Stacking: Results and Discussion}
\label{sec:stackinglh}

\begin{figure*}
\begin{center}
\includegraphics[width=1.0\linewidth]{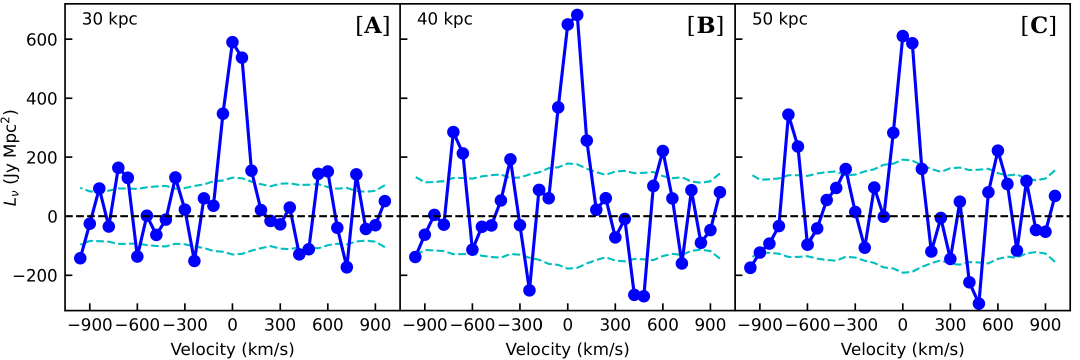}
\caption{The stacked \hii\ emission spectra of the 441 blue star-forming galaxies at $z \sim 0.35$ at spatial resolutions of [A]~30~kpc, [B]~40~kpc, and [C]~50~kpc [C]. The dashed curves show the 1$\sigma$ RMS noise in the frequency planes of the respective stacked cubes.
}
\label{fig:stack_specs}
\end{center}
\end{figure*}

\begin{figure*}
\begin{center}
\includegraphics[width=0.7\linewidth]{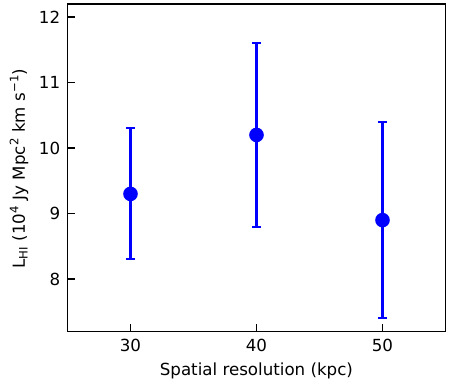}
\caption{The stacked \hii\ line luminosity, integrated over the central $\pm 90$ \kms, at spatial resolutions of 30~kpc, 40~kpc and 50~kpc. The three values are seen to be in excellent agreement, indicating that no \hii\ emission is resolved out at a spatial resolution of 30~kpc.
}
\label{fig:lh_resolution}
\end{center}
\end{figure*}

\begin{table*}
\centering
\caption{The stacked \hii\ line luminosities and the inferred average \hi\ masses at different spatial resolutions. {The uncertainties on the line luminosities are derived from measurement errors alone. The errors on the inferred average \hi\ masses are estimated by jackknife resampling and hence include sample variance.}}
\begin{tabular}{c c c c}
\hline 
Spatial resolution & $\lh$ & S/N & $\langle \mh \rangle$ \\
kpc & $(10^4\; Jy\;Mpc^2 \:km \: s^{-1})$ & & $10^9 \msun$ \\

\hline
30 & 9.3 $\pm$ 1.2 & 7.8 & 1.72 $\pm$ 0.28\\
40 & 10.2 $\pm$ 1.4 & 7.3 & 1.90 $\pm$ 0.39 \\
50 & 8.9 $\pm$ 1.5 & 5.9 & 1.65 $\pm$ 0.40 \\
\hline 
\end{tabular}
\label{tab:mh_resolution}
\end{table*}

\subsection{Identifying The Optimum Spatial Resolution}
\label{sec:resolution}

A critical decision in \hii\ stacking is whether to carry out the stacking via a scheme that downweights noisier sub-cubes (or spectra). Such weighting typically improves the signal-to-noise ratio (S/N) of the final stacked \hii\ emission signal. However, weighting the sub-cubes based on the RMS noise in flux density units results in high weights being assigned to the relatively few galaxies near the field centre. Conversely, weighting based on the RMS noise in luminosity density units introduces a redshift-dependent bias in the stacking results, as the lower-redshift sub-cubes are assigned a higher weight. To avoid the above biases, and to thus simplify the interpretation of the results, we chose to not assign any weights to the sub-cubes, despite the penalty in the S/N of the final stacked signal \citep[see also][]{chowdhury22apj}.   

Thus, for each spatial resolution (30, 40, and 50~kpc), we averaged the sub-cubes of the galaxies of the sample, pixel by pixel in luminosity density units, with no weights, to obtain the final stacked cube. We then fitted a second-order polynomial to the spectrum at each spatial pixel,  excluding the central $\pm 200$~\kms\ velocity range, and subtracted it out, to remove any residual spectral baseline. For each spatial resolution, the stacked cube was then Hanning-smoothed to, and re-sampled at, a velocity resolution of 60~\kms.

We then extracted the final stacked \hii\ spectrum from the central spatial pixel of the stacked cube, for each spatial resolution. The stacked spectrum shows a clear detection of the average \hii\ emission signal at all spatial resolutions. Finally, we obtained the RMS noise spectrum by measuring the RMS noise from an annular region excluding the central 60~kpc in each velocity plane.

As mentioned earlier, we do not {\it a priori} know the spatial extent of the stacked \hii\ emission signal, and hence carried out the stacking analysis at spatial resolutions of 30, 40, and 50~kpc. Figure~\ref{fig:stack_specs} shows the stacked \hii\ spectrum at  spatial resolutions of 30~kpc, 40~kpc, and 50~kpc; the dashed curves in each panel indicate the $\pm 1\sigma$ values for each channel. For each spectrum, we measured the velocity-integrated \hii\ line luminosity from the 3 central velocity channels (each of which has $\geq 1.5 \sigma$ significance in the spectrum at 30-kpc resolution). The error on the \hii\ line luminosity was estimated from the standard deviation of the integral calculated over the same velocity range for an ensemble of $10^4$ realizations of stacked spectra randomly misaligned in velocity.
Table~\ref{tab:mh_resolution} lists the velocity-integrated \hii\ line luminosities and inferred \hi\ masses (assuming that the \hii\ emission is optically thin; see Section~\ref{sec:blueavg} below) at each of the three spatial resolutions. Note that the statistical significances of the detections at spatial resolutions of 40~kpc and 50~kpc are lower than that at 30~kpc, because the RMS noise on the sub-cubes is higher at the coarser resolutions.

Figure~\ref{fig:lh_resolution} plots the measured stacked \hii\ line luminosity of the galaxies as a function of spatial resolution: it is clear that the measured \hii\ line luminosity at resolutions of 40~kpc and 50~kpc are entirely consistent with that at 30~kpc. This indicates that no \hii\ emission is being resolved out at a resolution of 30~kpc, i.e. that the entire \hii\ emission signal is contained well within the spatial resolution of 30~kpc. 

To formally demonstrate this, we followed the approach of \citet{chowdhury22apj}, stacking the 
difference spectra of the sub-cubes, to search for residual \hii\ emission that might have been resolved out at 30-kpc resolution. For each sub-cube at 40-kpc resolution (and correspondingly, at 50-kpc resolution), the difference spectrum was obtained by subtracting the spectrum at the  resolution of 30~kpc from that at the resolution of 40~kpc. No evidence for residual \hii\ emission --- at $\geq 2\sigma$ statistical significance --- was found upon stacking the difference spectra at resolutions of either 40~kpc or 50~kpc. We hence conclude that 30~kpc is the optimal spatial resolution for the \hii\ stacking analysis. Our final results will hence be quoted at this spatial resolution.

\begin{figure*}
\begin{center}
\includegraphics[scale=1.0]{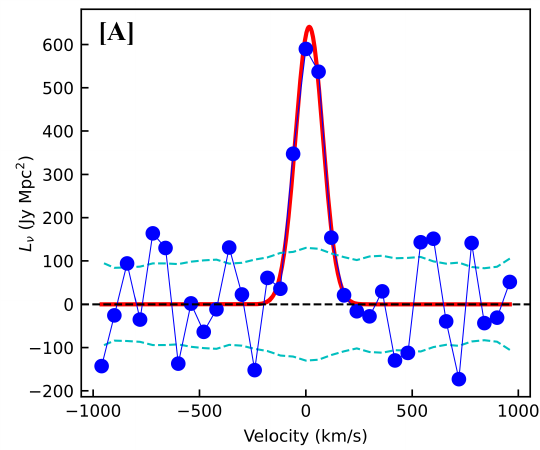}
\includegraphics[scale=1.0]{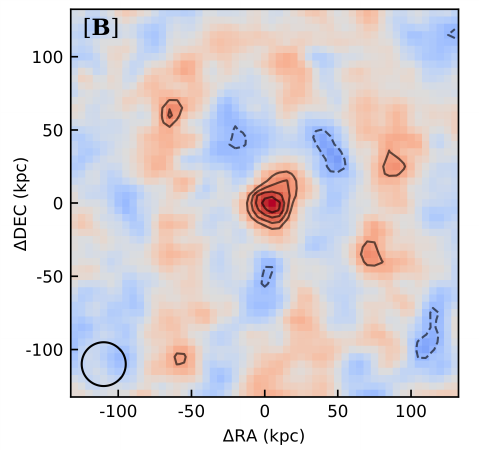}
\caption{The stacked \hii\ emission of the 441 blue star-forming galaxies at $z \sim 0.35$ in our sample at a spatial resolution of 30~kpc. The left panel [A] shows the stacked spectrum at a velocity resolution of 60 \kms. The dashed curves show the RMS noise in the frequency planes of the stacked cube. {The best-fit single-Gaussian profile is shown as the solid red curve.} The right panel [B] shows the image obtained by integrating over the three frequency channels covering $\pm 90$ \kms\ around the central velocity of the stacked \hii\ line profile of [A]. The contours indicate $(-3, 3, 4, 5, 6) \times$ the RMS noise in the image. Negative contours are shown as dashed curves. The circle at the lower left corner shows the spatial resolution of 30~kpc. See main text for details.
}
\label{fig:stacked}
\end{center}
\end{figure*}

\begin{figure}
\begin{center}
\includegraphics[width=0.49\linewidth]{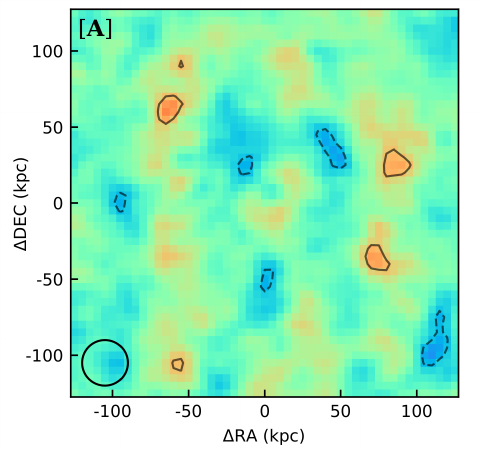}
\includegraphics[width=0.49\linewidth]{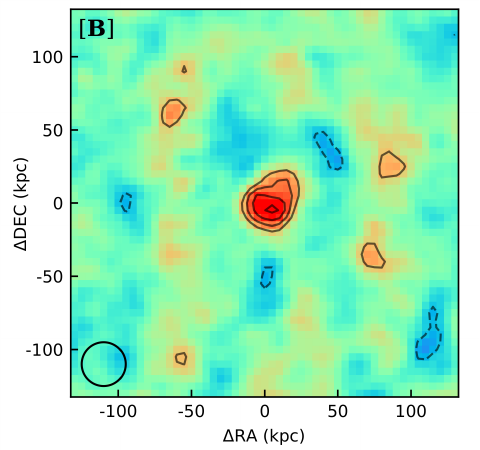}
\caption{[A] The residual map after subtracting the stacked PSF averaged over the three frequency channels covering $\pm 90$ \kms\ around the centre of the stacked \hii\ line. The contours represent significance levels of -3, 3, 4, 5 and 6 times the RMS noise in the map. Negative contours are shown as dashed curves. The circle at the lower left corner shows the spatial resolution of 30 kpc. [B]~The restored stacked \hii\ image, after adding a scaled version of the ``clean'' PSF (a circular Gaussian with an FWHM of 30~kpc) to the residual image of [A]. Note that the restored image has no $\pm4\sigma$ features. 
\label{fig:stack_residual}}
\end{center}
\end{figure}

\subsection{The Stacked \hii\ Signal}
\label{sec:stacked}

Figure \ref{fig:stacked}[A] shows the mean-stacked \hii\ spectrum at a spatial resolution of 30~kpc; again, the two dashed curves indicate the $\pm 1\sigma$ RMS noise values for each channel. Integrating over the central 3 velocity channels, the spectrum yields a velocity-integrated \hii\ line luminosity of ${L_{{{\rm H}{\textsc i}}, mean}} = (9.3 \pm 1.2)\times 10^4$~Jy~Mpc$^2$~km~s$^{-1}$, and an average \hi\ mass of $(1.72 \pm 0.22) \times 10^9 \; \msun$ for the 441 galaxies of the sample. A Gaussian fit to the line profile of Figure~\ref{fig:stacked}[A] yields a line FWHM of $151 \pm 29$~\kms.

Figure~\ref{fig:stacked}[B] shows the moment-0 image of the stacked \hii\ emission at a spatial resolution of 30~kpc, obtained by integrating the 3 central velocity channels within the line FWHM. An unresolved \hii\ emission source is clearly visible at the centre of the image. We note that the stacked emission has not been ``cleaned'', i.e. the point spread function (PSF) of the telescope has not been deconvolved from the image. The moment-0 image of Figure~\ref{fig:stacked}[B] thus contains correlated features arising from the undeconvolved PSF. 

Figure~\ref{fig:stack_residual} shows the residual image after carrying out a first-order deconvolution of the PSF from the ``dirty'' image of Figure~\ref{fig:stacked}[B]. This was done by subtracting a scaled version (with the same peak value) of the stacked PSF, following the approach of \citet{chowdhury22apj}.  The stacked PSF was obtained by spatially smoothing, spectrally interpolating, and spatially regridding the PSFs of the individual sub-cubes (as described in Section~\ref{sec:subcubes}), and then stacking the PSF sub-cubes with the same weights that were used in the \hii\ stacking. Finally, we averaged the PSFs of the central 3 channels to obtain the ``effective'' PSF of the image. As emphasized by \citet{chowdhury22apj}, this stacked PSF is not the true PSF of the stacked image of Figure~\ref{fig:stacked}[B], because the sub-cubes from the different observing cycles have slightly different PSFs, and one cannot simply average the PSFs to obtain the true PSF. However, the stacked PSF is likely to be a good approximation of the true PSF here, due to the very similar UV coverage in the different observing cycles, implying that the PSFs of the different cycles are similar to each other. 

No statistically significant emission can be discerned in the residual image of Figure~\ref{fig:stack_residual}. The lack of residual emission in this image  indicates that the stacked \hii\ emission signal is indeed spatially unresolved, as suggested by the excellent match between the stacked \hii\ line luminosities at 30, 40, and 50~kpc.

We also carried out median stacking of the sub-cubes which, for signals that are well below the noise, formally yields the ``local'' mean of the stacked signals \citep[the mean of the values within $\pm 1\sigma$ of the median; ][]{white07apj}. This too yielded a clear detection of the median \hii\ emission of the sample, at a statistical significance of $\approx 7.2 \sigma$, with a (velocity integrated) median \hii\ line luminosity of 
\begin{equation}
{L_{{{\rm H}{\textsc i}}, median}} = (6.61 \pm 0.92)\times 10^4\; {\rm Jy\;Mpc^2 \:km \: s^{-1}}.
\end{equation}
The ratio of the mean-stacked \hii\ line luminosity to the median-stacked \hii\ line luminosity is thus $\approx 1.4$.

\subsection{The Average \hi\ Mass of Blue Star-forming Galaxies at $z \approx 0.35$}
\label{sec:blueavg}

Assuming optically thin \hii~emission, we use the mass -- luminosity relation 
\begin{equation}
 \mh\ / \msun = 1.86 \times 10^4 \times [ \lh/ (Jy\;Mpc^2 \:km \: s^{-1})]
\end{equation} 
to determine the average \hi\ mass of the 441 blue star-forming galaxies of the sample. However, the measurement error on the stacked \hii\ line luminosity does not include an estimate of the sample variance, which is also a source of uncertainty on the average \hi\ properties of the sample. We hence estimated the net uncertainty, including both measurement error and sample variance, via jackknife resampling, and quote the jackknife error (which is larger than the measurement error) as the uncertainty on the average \hi\ mass of the sample. We obtain an average \hi\ mass of 
\begin{equation}
    {M_{{{\rm H}{\textsc i}}, mean}} = ( 1.72 \pm 0.28 ) \times 10^9 \: \msun  
\end{equation}
for our sample of 441 blue star-forming galaxies at $z_{\rm median} \approx 0.35$. 

We note that the cosmic volume covered by our sample, $\approx 4.7 \times 10^4 \: \rm{cMpc^3}$, is relatively small and hence our measurements could be affected by cosmic variance \citep[e.g.][]{driver10mnras}.

In the local Universe, galaxies exhibit a tight correlation between their \hi\ mass and \hi\ diameter \citep[e.g.][]{broeils97aa,wang16mnras}. At $z \approx 0$, an \hi\ mass of $\approx 1.7 \times 10^9\: \msun$ would correspond to an \hi\ diameter of $\approx 24$~kpc. This is consistent with our finding that 30~kpc is the optimum spatial resolution to recover the entire stacked \hii\ emission signal. Our results thus indicate that the local \hi\ mass-size relation is likely to also be valid at $z \approx 0.35$. {However, we emphasize that our shortest GMRT baseline corresponds to a maximum recoverable scale of $\gtrsim 130$~kpc at $z \gtrsim 0.2$. We hence cannot formally rule out the presence of extended \hii\ emission on scales $\gtrsim 130$~kpc, from the circumgalactic medium of the EGS galaxies.}

The median-stacked \hii\ line luminosity yields a median \hi\ mass of
\begin{equation}
    {M_{{{\rm H}{\textsc i}}, median}} = ( 1.23 \pm 0.25 ) \times 10^9 \: \msun  
\end{equation}
for our sample of blue star-forming galaxies at $z_{\rm median} = 0.35$. 

\subsection{The Median \hi-to-stellar Mass Ratio and \hi\ Depletion Timescale}
\label{ref:median}

For most distributions, the ratio of the medians of two quantities is a good approximation to the median of the ratios. Conversely, the ratios of the means does not usually provide a good estimate of the mean of the ratios. Earlier studies have hence referred to the ratios of the mean of the \hi\ mass to the mean stellar mass or the mean SFR as the ``characteristic'' \hi-to-stellar mass ratio and the ``characteristic'' \hi\ depletion timescale, respectively \citep[e.g.][]{chowdhury22apj,chowdhury22scaling,bera23scaling}. In the present case, our clear detection of the median-stacked \hii\ emission signal allows us to directly estimate the median values of the \hi-to-stellar mass ratio and the \hi\ depletion timescale for blue star-forming galaxies at $z \approx 0.35$.

The median stellar mass of our sample of 441 blue star-forming galaxies is $\approx 4.5 \times 10^8 \; \msun$. Combining this with the median \hi\ mass, we obtain a median \hi-to-stellar mass ratio of
\begin{equation}
    \mu = \frac{{M_{{{\rm H}{\textsc i}}, median}}}{\mstar} = 2.7 \pm 0.5
\end{equation}
for blue star-forming galaxies at $ z\approx 0.35$.

We combined the stellar masses of the 441 galaxies of the sample with the main-sequence relation of \citet{popesso23} to obtain their individual SFRs; this yielded a median SFR of $\approx 0.35 \: \msunyr$. Combining this with the median \hi\ mass yields a median \hi\ depletion timescale of 
\begin{equation}
    t_{\rm dep} = \frac{{M_{{{\rm H}{\textsc i}}, median}}}{\rm SFR} = ( 3.5 \pm 0.7 ) \; {\rm Gyr}.
\end{equation}

\begin{figure*}
\begin{center}
\includegraphics[width=0.49\linewidth]{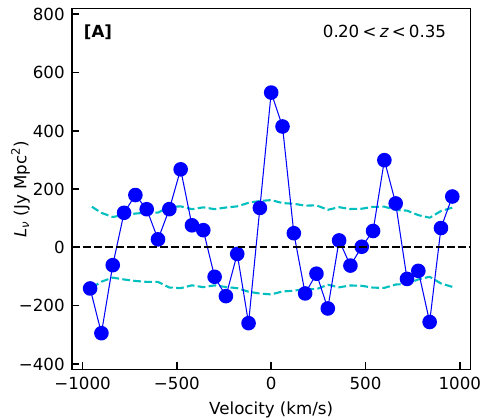}
\includegraphics[width=0.49\linewidth]{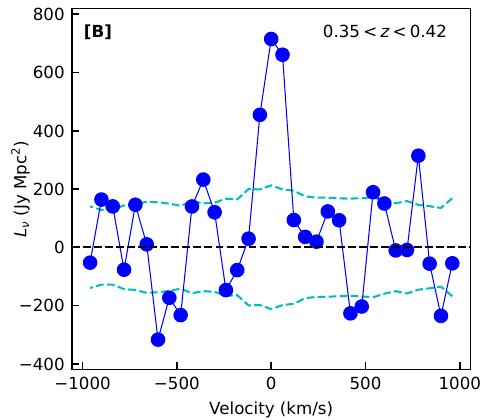}
\includegraphics[width=0.50\linewidth]{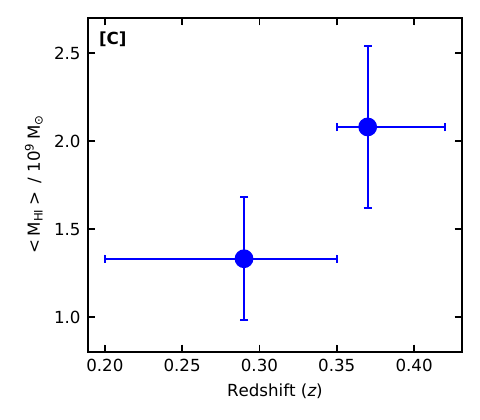}
\caption{{Redshift evolution of the stacked \hii\ emission from blue galaxies in the EGS. The upper panels show the stacked \hii\ emission spectra for the redshift ranges [A]~$0.20 < z < 0.35$ and [B]~$0.35 < z < 0.42$. For the lower redshift sample, the stacking of the subcubes was carried out using weights so as to match its stellar mass distribution to that of the higher redshift sample. The lower panel [C] shows the dependence of the average \hi\ mass of blue galaxies with $M_* > 10^{8.2}\: \msun$ over $z = 0.2-0.42$: we find no evidence for evolution over this redshift range.}
}
\label{fig:spec_zbins}
\end{center}
\end{figure*}

\subsection{Redshift Evolution over $0.20 < z < 0.42$}
\label{sec:zbins}

{
We investigated possible redshift evolution of the average \hi\ mass of blue star-forming galaxies over the redshift range $0.20 < z < 0.42$ by dividing the blue galaxy sample into two subsamples about the median redshift of $z = 0.35$. In order to make a fair comparison between the average \hi\ masses of blue galaxies in the two redshift bins, we matched the stellar-mass distributions of the subcubes by first restricting to blue galaxies with $M_* > 10^{8.2}\,\msun$, and then applying weights to the stellar mass distribution of the subcubes of the lower redshift bin so that its $M_*$ distribution matches that of the upper-redshift bin. There are 171 and 224 unique blue galaxies, and 662 and 741 subcubes, in the lower and higher redshift bins, respectively, with $M_* > 10^{8.2}\,\msun$. For each subcube in the lower-redshift bin, the stellar-mass-dependent weight, $w (M_*)$, was calculated using a kernel density estimator of the stellar mass distribution function of the subcubes in the upper-redshift bin with a Gaussian kernel and width $h=0.2$ dex (comparable to the typical uncertainties in the stellar masses), i.e.  
\begin{equation}
w (M_*) = \frac{1}{N_{up} h \sqrt{2\pi}} \sum_{i=1}^{N_{up}} \exp{\left[ \frac{ - (\log M_* - \log M_{*, i})^2}{2 h^2}\right]} \; ,
\end{equation}
where the index $i$ runs over all subcubes in the upper-redshift bin and $N_{up}$ is the total number of subcubes in this bin.}

{We then followed the \hii\ stacking procedure of Section~\ref{sec:stacking} to stack the \hii\ signals of the subcubes in the two redshift bins, using a spatial resolution of 30~kpc and the above weights for the subcubes of the lower redshift bin. The median stellar mass in each redshift bin is $5.6 \times 10^8 \, \msun$. Figure~\ref{fig:spec_zbins}[A] and [B] show the stacked \hii\ emission spectra for the galaxies in the lower and higher redshift bin, respectively. The measured average \hi\ masses for the two redshift bins are listed in Table~\ref{tab:zbin} and plotted against redshift in Figure~\ref{fig:spec_zbins}[C], where the quoted errors include those from jackknife resampling. We find that the average \hi\ masses in the two redshift bins are in agreement within $1.3\sigma$ significance. We thus find no significant evidence for evolution in the \hi\ properties of blue star-forming galaxies over the redshift interval $z = 0.2-0.42$.
}

\begin{table*}
\centering
\caption{The average \hi\ masses of blue galaxies with $M_* > 10^{8.2}\: \msun$ in two redshift bins. The errors on $\lh$ are measurement errors whereas the errors on $\mh$ are from jackknife resampling.}
\begin{tabular}{c c c c c}
\hline 
Redshift range & $z_{median}$ & Number (subcubes) & $\lh$ & $\langle \mh \rangle$ \\
 & & & $(10^4\; Jy\;Mpc^2 \:km \: s^{-1})$ & $10^9 \, \msun$ \\

\hline
0.20 -- 0.35 & 0.29 & 171 (662) & 7.15 $\pm$ 1.34 & 1.33 $\pm$ 0.35 \\
0.35 -- 0.42 & 0.37 & 224 (741) & 11.18 $\pm$ 2.10 & 2.08 $\pm$ 0.46 \\
\hline 
\end{tabular}
\label{tab:zbin}
\end{table*}

\subsection{The Average \hi\ Content of Red Galaxies at $z \approx 0.35$}
\label{sec:redavg}

There were initially 101 red galaxies\footnote{Note that the red galaxy sample does not include known AGN hosts, as described in Section~\ref{sec:sample}.} in our galaxy sample (see Section~\ref{sec:sample}). After all data editing, we retained {68} red galaxies (with {232} independent sub-cubes). No statistically-significant \hii\ emission signal was identified on stacking the sub-cubes of these {68} galaxies. Our non-detection of the stacked \hii\ emission signal at a spatial resolution of 30~kpc yields the $3\sigma$ upper limit 
\begin{equation}
    {M_{{{\rm H}{\textsc i}}, mean}} \leq 1.1 \times 10^9 \: \msun  
\end{equation}
on the average \hi\ mass of the sample, for an assumed line FWHM of 180~\kms. The median stellar mass of the red galaxy sample is $ \mstar = 1.1 \times 10^{11}\: \msun$ (from Equation~\ref{eqn_lsmfit_red}). We then obtain a $3\sigma$ upper limit of 
\begin{equation}
    \frac{{M_{{{\rm H}{\textsc i}}, mean}}}{\mstar} \lesssim 0.01
\end{equation}
on the characteristic H{\sc i}-to-stellar mass ratio for red galaxies. Although the number of red galaxies in our sample is small, this suggests that red galaxies at $z \approx 0.35$ are \hi-deficient compared to blue star-forming galaxies at the same redshift.

\begin{figure*}
\begin{center}
\includegraphics[width=0.49\linewidth]{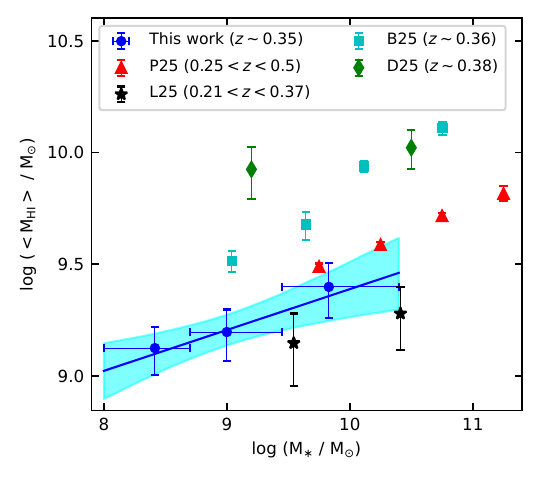}
\includegraphics[width=0.49\linewidth]{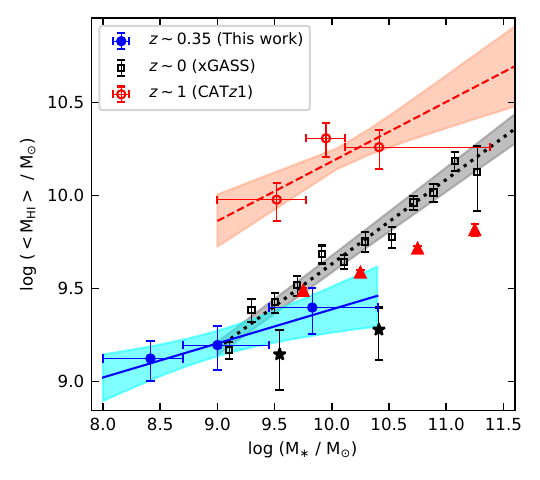}
\caption{{[A]~Comparison of the $\mh - M_*$ scaling relations at $z \sim 0.35$. The blue circles indicate results from the GMRT-EGS survey \citep[this work;][]{bera23scaling}, the cyan squares from a combination of MIGHTEE-HI and VLA-CHILES \citep[B25; ][]{bianchetti25} , the black stars from VLA-CHILES \citep[L25;][]{chiles25evolution}, the red triangles from MIGHTEE-HI \citep[P25; ][]{pan25mnras}, and the green diamonds from MALS \citep[D25;][]{depalma25apjl}. Note that, except for the blue points from the present work, the error bars associated with other measurements do not include sample variance. See main text for discussion. [B]~Comparison between $\mh - M_*$ scaling relations at different redshifts. For $z \approx 0.35$, the symbols are the same as those in [A]; the open red circles are from the GMRT-CAT$z$1 survey at $z \approx 1$ \citep[C22;][]{chowdhury22scaling}, while the open black squares are from the xGASS survey at $z \approx 0$ \citep[average \hi~masses in 0.2 dex stellar mass bins;][]{catinella18mnras}. 
}
\label{fig:mh_ms_z}}
\end{center}
\end{figure*}

\subsection{Comparisons with other \hii\ emission surveys}
\label{sec:other-surveys}

{The redshift evolution of the \hi\ properties of galaxies has been a subject of much interest over the last few years. At $z \gtrsim 1$, the only results so far are from the GMRT \citep{chowdhury20nature,chowdhury22apj,kaur26apjl}, which find clear evidence that the \hi\ mass of star-forming galaxies at $z \approx 1$ is higher by a factor of $\approx 3$ than that of their counterparts (with the same stellar mass) at $z \approx 0$. Specifically, \citet{chowdhury22scaling} found that the $\mh - \mstar$ relation at $z \approx 1$ is offset upwards by this factor compared to the $\mh - \mstar$ relation at $z \approx 0$.}

{The situation appears less clear at intermediate redshifts, $z \approx 0.3-0.5$, where there have been a number of estimates of the $\mh - \mstar$ relation in star-forming galaxies from different groups \citep[e.g.][]{bera23scaling,bianchetti25,chiles25evolution,depalma25apjl,pan25mnras}, from the EGS, VLA-CHILES, MIGHTEE-HI, and MALS surveys. Figure~\ref{fig:mh_ms_z}[A] shows a comparison between the different $\mh - \mstar$ relations at $z \approx 0.35$ from the above works \citep[where we have used results for the redshift range $0.21 < z < 0.37$ from ][]{chiles25evolution}. It is clear that the $\mh - \mstar$ relations of \citet{bera23scaling}, \citet{chiles25evolution}, and \citet{pan25mnras}, from the GMRT-EGS, VLA-CHILES, and MIGHTEE-HI surveys, respectively, are in reasonable agreement. Conversely, the relations of \citet[][MIGHTEE-HI + CHILES]{bianchetti25} and \citet[][MALS]{depalma25apjl} are clearly offset to higher $\langle \mh \rangle$ values for the same stellar mass range. }

{The different studies above used different approaches to carry out the \hii\ stacking. \citet{bera23scaling} followed the approach presented in this work, of convolving the subcubes of all galaxies to the same spatial resolution, and then measuring the \hi\ mass at different spatial resolutions to identify the optimal spatial resolution for the \hii\ stacking. The final average \hi\ mass was measured from a single-pixel spectrum, obtained from the spatial centre of the ``dirty'' (i.e. non-deconvolved) stacked \hii\ cube. For unresolved \hii\ emission, this approach directly yields the \hii\ line flux density \citep[see also][]{chowdhury22apj,kaur26apjl}. Deconvolution of the stacked PSF found no evidence for residual \hii\ emission, indicating that the \hii\ emission signal is indeed unresolved (see Figure~\ref{fig:stack_residual} and associated discussion). In the case of VLA-CHILES, \citet{chiles25evolution} also stacked subcubes, but then used the stacked PSF to {\tt clean} the stacked \hii\ emission cubes, and thus deconvolve the PSF. As pointed out by \citet{chowdhury22apj}, different galaxies have different PSFs (e.g. due to different data editing and hence UV coverage at different redshifts), and hence deconvolving the stacked PSF is only correct to first order. However, this approach too should produce, to first order, accurate \hii\ line flux densities. Finally, \citet{pan25mnras} extracted the \hii\ spectra by integrating over a spatially-extended region of each ``dirty'' subcube, but then normalized the results using an integral over the same region in the PSF. This approach too should yield an accurate \hii\ line flux density, as long as the region is sufficiently large that the emission is unresolved.}

{In the case of \citet{bianchetti25} and \citet{depalma25apjl}, the authors stacked \hii\ spectra obtained by integrating over a spatially-extended region in each ``dirty'' subcube. However \citep[unlike][]{pan25mnras}, they {either did not normalize the resultant values (N.~Gupta, private communication) or normalized by a Gaussian fit to the main lobe of the dirty beam rather than by an integral over the dirty beam over the same region (A.~Bianchetti, private communication)}. As noted by \citet{jorsater95aj}, flux densities measured from spatially-extended regions of ``dirty'' (or even lightly {\tt cleaned}) cubes {are biased, and may be over-estimated, with the results depending on the details of the PSF, the area over which the averaging is carried out, etc. We note that this is a general result in radio interferometry and is not specific to \hii\ stacking \citep{jorsater95aj}.} To summarize, the spectra of \citet{bianchetti25} and \citet{depalma25apjl} {are not normalized correctly} and their measured \hii\ line flux densities and \hi\ masses, and any inferred scaling relations, {hence do not appear to be reliable}.}

{Figure~\ref{fig:mh_ms_z}[B] shows a comparison between the three ``reliable'' $\mh - \mstar$ relations at $z \approx 0.35$ \citep{bera23scaling,pan25mnras,chiles25evolution} to those at $z \approx 1$ \citep{chowdhury22scaling} and $z \approx 0$ \citep{catinella18mnras}\footnote{We emphasize that the error bars of the MIGHTEE-HI and VLA-CHILES points do not include estimates of the variance via bootstrap or jackknife resampling;  this is likely to be significant due to the relatively small number of galaxies in each stellar mass bin.}. It is clear that there is significant evolution in the $\mh - \mstar$ relation from $z \approx 1$ to $z \approx 0.35$, but little evidence for evolution over the last 4~Gyr, from $z \approx 0.35$ to $z \approx 0$.  {The evolution in the \hi\ properties from $z \approx 1$ to $z \approx 0.35$ appears to be because the gas accretion on to star-forming galaxies is insufficient to balance the decline in their \hi\ content in the conversion to molecular gas and star-formation \citep{chowdhury20nature,chowdhury22apjl,chowdhury23acc}. Conversely, the average gas accretion rate over $z \approx 0.35$ to $z \approx 0$ appears to balance the consumption of \hi\ in the process of star-formation over the same period, resulting in the observed lack of evolution in the \hi\ properties of star-forming galaxies  \citep{bera23acc}. The physical causes for the above transition in the baryon cycle of galaxies are not entirely clear.}

{Finally, we emphasize that the GMRT-EGS survey covers a relatively small cosmic volume, just $\approx 4.7 \times 10^4$~cMpc$^{3}$. Similarly, the VLA-CHILES survey of \citet{chiles25evolution} has a cosmic volume of $\approx 3 \times 10^5$~cMpc$^3$ for the full redshift range $0.09 < z < 0.47$, and $\approx 1.1 \times 10^5$~cMpc$^3$ for the redshift range $0.21 < z <0.37$ \citep[in fact, the effective cosmic volume of the VLA-CHILES results shown here is $< 1.1 \times 10^5$~cMpc$^3$ due to their use of inverse-variance weights in the stacking; e.g.][]{kaur26apjl}. In the case of MIGHTEE-HI, the full comoving volume is $< 10^6$~cMpc$^3$, although again weighted stacking was used, due to which the effective cosmic volume is significantly lower than $10^6$~cMpc$^3$ \citep{sinigaglia24,pan25mnras}. This implies that each of the three surveys have significant uncertainty in their estimates of the average \hi\ properties of galaxies, due to cosmic variance \citep{driver10mnras}. Further, both VLA-CHILES and MIGHTEE-HI cover similar redshift ranges in the COSMOS survey field, and thus have overlapping survey volumes. The fact that similar $\mh - \mstar$ relations are obtained from all three surveys, in two very different regions of the sky (the EGS and COSMOS) and with three different telescopes, suggests that cosmic variance may not dominate the current uncertainties in the \hi\ properties of galaxies at $z \approx 0.4$. However, surveys of significantly larger volumes, $\approx 10^7$~cMpc$^{3}$ \citep[e.g.][]{chowdhury22apj}, will be critical in obtaining reliable estimates of the average \hi\ properties of galaxies at $z \approx 0.4$, {to probe the evolution of the gas content of galaxies at intermediate redshifts.} 
}

\section{Summary}
\label{sec:sum}

We have used the GMRT Band-5 receivers to carry out a 347-hour, $\approx 970-1370$~MHz, single-pointing survey of the EGS, aiming to detect \hii\ emission from galaxies out to $z \approx 0.4$. The total on-source time was $\approx 250$-hr. The GMRT 1.2~GHz continuum image of the EGS has an RMS noise of $\approx 2.0\, \mu$Jy~Beam$^{-1}$ and an angular resolution of $\approx 2\farcs5 \times 2\farcs3$, the deepest radio image of the EGS till date. The final GMRT spectral cube has an RMS noise of $\approx 55\, \mu$Jy~Beam$^{-1}$ per 97.5~kHz channel at a frequency of $\approx 1.1$~GHz, at an angular resolution of $\approx 3.9''$. 

After all exclusions, there are 441~blue star-forming galaxies and {68}~red galaxies in the EGS at $z \approx 0.2-0.42$, with accurate DEEP2/DEEP3 spectroscopic redshifts, lying within the FWHM of the GMRT primary beam at the redshifted \hii\ line frequency, and with their \hii\ emission lines redshifted into our frequency coverage at frequencies not significantly affected by RFI. The blue galaxies have a median stellar mass of $M_* = 4.5 \times 10^8 \; M_\odot$ and a median SFR of $\approx 0.35 \; M_\odot$~yr$^{-1}$, while the red galaxies have a median stellar mass of $1.1\times 10^{11} \; M_\odot$

We stacked the \hii\ emission signals from these two galaxy sub-samples, resulting in a clear detection of the stacked \hii\ emission signal for the blue galaxy sample, but not for the red galaxy sample. For the red galaxies, we convolved all galaxy sub-cubes to a spatial resolution of 30~kpc before carrying out the stacking, and  obtain $3\sigma$ upper limits of ${M_{{{\rm H}{\textsc i}}, mean}} < 1.1 \times 10^9 \; M_\odot$ and ${M_{{{\rm H}{\textsc i}}, mean}}/M_* < 0.01$ on the average \hi\ mass and the characteristic \hi-to-stellar mass ratio.

For the blue galaxies, the stacking was done after convolving all galaxy sub-cubes to three spatial resolutions, 30~kpc, 40~kpc, and 50~kpc, with the average \hii\ line luminosity measured independently at each resolution. We found that the average \hii\ line luminosity at spatial resolutions of 40~kpc and 50~kpc is consistent with that at a resolution of 30~kpc, indicating that no \hii\ emission is being resolved out at the latter resolution. A first-order deconvolution of the stacked GMRT point-spread function at a spatial resolution of 30~kpc also showed no evidence for statistically-significant residuals in the stacked \hii\ image, also indicating that no \hii\ emission is being resolved out at this spatial resolution. 

We obtained an average \hi\ mass of ${M_{{{\rm H}{\textsc i}}, mean}} = ( 1.72 \pm 0.28 ) \times 10^9 \: \msun$ and a median \hi\ mass of ${M_{{{\rm H}{\textsc i}}, median}} = ( 1.23 \pm 0.25 ) \times 10^9 \: \msun $ for the 441 blue galaxies of the sample at an average redshift of $z \approx 0.35$. The median \hi-to-stellar mass ratio and median \hi\ depletion timescale of the blue galaxies are $(2.7 \pm 0.5)$ and $(3.5 \pm 0.7)$~Gyr, respectively. 

{We subdivided the blue galaxies into two redshift bins, $0.2 < z < 0.35$ and $0.35 < z < 0.42$, and compared the average \hi\ mass of the galaxies in the two bins, after matching the stellar-mass distributions of the two subsamples. We find that the average \hi\ mass of the galaxies in the two bins is in good agreement, and thus find no evidence for evolution over the redshift range $0.2 < z < 0.42$.}

We compared the $\mh - \mstar$ relation obtained in the GMRT-EGS survey \citep{bera23scaling} with $\mh - \mstar$ relations obtained from recent surveys with the VLA and MeerKAT telescopes \citep{chiles25evolution,bianchetti25,pan25mnras,depalma25apjl}. We find good agreement between the $\mh - \mstar$ relations of the GMRT-EGS, VLA-CHILES, and MIGHTEE-HI surveys of \citet{bera23scaling}, \citet{chiles25evolution}, and \citet{pan25mnras}, respectively. The $\mh - \mstar$ relations of \citet{bianchetti25} and \citet{depalma25apjl} are offset to higher values, apparently due to the lack of appropriate normalization in their flux density estimates from spatially-extended regions in undeconvolved cubes. The reasonable agreement between the $\mh - \mstar$ relations of the GMRT-EGS, MIGHTEE-HI, and VLA-CHILES \hii\ surveys at $z \approx 0.35$ suggests that cosmic variance may not dominate the uncertainties in our current estimates of the \hi\ properties of galaxies at intermediate redshifts. However, measurements of the \hi\ properties from  significantly larger cosmic volumes, $\gtrsim 10^6$~cMpc$^3$, are needed to verify this. Comparing to the $\mh - \mstar$ relations at $z \approx 0$ and $z \approx 1$, we  find that the \hi\ properties of star-forming galaxies show significant evolution over the redshift range $z \approx 0.35-1$, but little evolution over the last 4~Gyr, $z \approx 0-0.35$.

In earlier papers, we have used the data of the GMRT EGS survey to determine the \hi\ scaling relations at $z \approx 0.35$ with stellar mass and absolute B-magnitude \citep{bera23scaling}, the \hi\ mass function at $z \approx 0.35$ \citep{bera22himf}, and the gas accretion rate between $z \approx 0$ and $z \approx 0.35$ \citep{bera23acc}. In future work, we will use the spectral cubes presented here to carry out searches for \hii\ emission from individual galaxies out to $z \approx 0.4$. 


\section*{Acknowledgments}
We thank an anonymous referee for a detailed and careful report that significantly improved this manuscript. We thank the staff of the GMRT who have made these observations possible. The GMRT is run by the National Centre for Radio Astrophysics of the Tata Institute of Fundamental Research. N.K. thanks Aditya Chowdhury and Balpreet Kaur for many discussions on \hii\ stacking that have contributed to his understanding, and to this paper. We thank Benjamin Weiner and Kevin Bundy for providing us with the SFRs and stellar masses of the EGS galaxies, and Hengxing Pan for providing us with the average \hi\ masses from the MIGHTEE-HI stacks. A.B. acknowledges support through project CORTEX (NWA.1160.18.316) of the research programme NWA-ORC which is financed by the Dutch Research Council (NWO). N.K. acknowledges support from the Department of Science and Technology via a Swarnajayanti Fellowship (DST/SJF/PSA-01/2012-13), and from the Anusandhan National Research Foundation of the Department of Science and Technology, via a J. C. Bose Fellowship (JCB/2023/000030). A.B., N.K., $\&$ J.N.C. also acknowledge the Department of Atomic Energy for funding support, under project 12-R\&D-TFR-5.02-0700. 


\bibliography{galaxyrefs}{}
\bibliographystyle{aasjournalv7}

\end{document}